\documentclass[journal,comsoc]{IEEEtran}
\IEEEoverridecommandlockouts
\usepackage{times}
\usepackage{amsmath,amssymb}
\usepackage{graphicx}
\usepackage{color}
\usepackage{soul}
\usepackage{enumerate} 
\usepackage{subcaption}
\usepackage{cite}
\usepackage{multirow,tabularx}
\usepackage{cases}
\usepackage{ifthen}
\usepackage[ruled,vlined,linesnumbered]{algorithm2e}
\usepackage{wasysym}
\usepackage{stackrel}
\usepackage{bm}
\usepackage{placeins}
\usepackage{float}
\SetKwInput{KwInput}{Input}                
\SetKwInput{KwOutput}{Output}
\SetKwInput{KwData}{Initialize}

\SetArgSty{textnormal}

\newcommand{\hide}[1]{\ifthenelse{\boolean{false}}{#1}{}}
\newcommand\norm[1]{\left\lVert#1\right\rVert}
\newcommand\abs[1]{\left\lvert#1\right\rvert}

\newcommand{\qed}{\nobreak \ifvmode \relax \else
      \ifdim\lastskip<1.5em \hskip-\lastskip
      \hskip1.5em plus0em minus0.5em \fi \nobreak
      \vrule height0.75em width0.5em depth0.25em\fi}

\newcommand{\barr}{\begin{array}}
\newcommand{\earr}{\end{array}}

\newcommand{\benum}{\begin{enumerate}}
\newcommand{\eenum}{\end{enumerate}}

\newcommand{\bsp}{\begin{slide*}}
\newcommand{\esp}{\end{slide*}}
\newcommand{\bsl}{\begin{slide}}
\newcommand{\esl}{\end{slide}}

\IEEEoverridecommandlockouts

\usepackage{xcolor,cite,etoolbox}
\makeatletter 
\pretocmd\@bibitem{\color{black}\csname keycolor#1\endcsname}{}{\fail}
\newcommand\citecolor[1]{\@namedef{keycolor#1}{\color{black}}}
\newcommand\citeteal[1]{\@namedef{keycolor#1}{\color{black}}}
\newcommand\citered[1]{\@namedef{keycolor#1}{\color{black}}}
\makeatother
\citeteal{Belmekki2024ProcIEEE}
\citeteal{Jamshed2025CSM}
\citeteal{Smida2024ProcIEEE}
\citeteal{Ngo2024ProcIEEE}
\citeteal{Shamsabadi2024LCOMM}
\citeteal{Belmekki2024OJCOMS}
\citeteal{yadav2023IEEEWCM}
\citered{Shamsabadi2024ICCW}
\citered{Shamsabadi2026TWC}
\citered{ITU_M2101}
\citered{BenTal2001}
\citered{WRC23}
\citered{cvx}
\citered{Anjapuli2026VTC}
\citecolor{grace2001JECE}
\citecolor{Djuknic1997IEEECM}
\citecolor{ElJabu2001IEEETVT}
\citecolor{Arum2023IEEETMC}
\citecolor{zakaria2019IEEEAccess}
\citecolor{Zeng2016IEEECM}
\citecolor{mozaffari2019IEEECSnT}
\citecolor{zhao2019IEEETCOM_uav_trajectory}
\citecolor{pang2020IEEETCOM_uav_user}
\citecolor{zhu2022IEEETWC_multi_uav}
\citecolor{zhu2020IEEEJSAC_uav_fd_relay}
\citecolor{xiao2017IEEEWCM_fd_mmw}
\citecolor{roberts2021IEEEWCM_fd_mmw}
\citecolor{mei2019IEEEJSAC_uav_user}

\newcommand{\phase}{\mathord{\mathchoice{\scalebox{1.2}{$\displaystyle\angle$}}{\scalebox{1.2}{$\textstyle\angle$}}{\scalebox{1.4}{$\scriptstyle\angle$}}{\scalebox{1.4}{$\scriptscriptstyle\angle$}}}}
\begin{document}
\title{Energy-Efficient Full-Duplex HAPS Relaying for Integrated Terrestrial--NTN}
\author{\noindent \begingroup\centering{Animesh Yadav, \textit{Senior Member, IEEE}}, and Halim Yanikomeroglu, \textit{Fellow, IEEE}\endgroup
\thanks{

Part of this work has been accepted for presentation at the IEEE Consumer Communications \& Networking Conference (CCNC), Las Vegas, NV, USA, Jan. 9--12, 2027 \cite{Yadav2027CCNC}. A. Yadav is with the School of Electrical Engineering and Computer Science, Ohio University, Athens, OH 45701 USA (e-mail: yadava@ohio.edu). H. Yanikomeroglu is with the Non-Terrestrial Networks (NTN) Lab., Department of Systems and Computer Engineering, Carleton University, Ottawa, ON K1S 5B6, Canada (e-mail: halim@sce.carleton.ca). }
}
%
\maketitle
\begin{abstract}
Cell-edge users (CEUs) in dense urban networks suffer from severe path loss, blockage, and inter-cell interference. To address this issue, we propose a full-duplex high-altitude platform station (FD-HAPS) that relays the data of the CEUs of multiple millimeter-wave cells over line-of-sight links, while each base station (BS) serves clusters of cell-center users and CEUs via non-orthogonal multiple access (NOMA). Since the hybrid arrays of the BSs and the FD-HAPS consume substantial power, we jointly design their hybrid precoders and the FD-HAPS combiner to maximize the energy efficiency, defined as an edge-fair throughput per unit of consumed power, subject to power and quality-of-service constraints and accounting for residual self-interference. The resulting non-convex fractional program is solved by a convergent algorithm based on Dinkelbach's method, alternating optimization, and successive convex approximation, which can run in parallel across sub-bands. Numerical results show that the FD-HAPS substantially improves the CEU rates over terrestrial-only and orthogonal multiple access benchmarks.
\end{abstract}

\IEEEpeerreviewmaketitle{\noindent }
\section{Introduction}
Next-generation and beyond (nGB) wireless networks must deliver high and uniform data rates to a wide variety of services, including extended reality and connected autonomous systems \cite{ITU_M2160}. Providing these services is particularly demanding in dense urban and metropolitan areas due to the anticipated high user density. In such areas, service quality for cell-edge users (CEUs) remains the bottleneck, since they experience high path loss, severe shadowing and blockage by buildings, and strong inter-cell interference (ICI) from the neighboring cells. Coordinated multipoint (CoMP) transmission \cite{gesbert2010IEEEjsac} and cell-free massive multiple-input multiple-output (MIMO) \cite{Ngo2024ProcIEEE} mitigate ICI through base station (BS) cooperation, but they cannot restore the links that are blocked by buildings. In such non-line-of-sight (NLoS) conditions, terrestrial cooperation alone cannot provide reliable service to the CEUs.

Non-terrestrial networks (NTNs), which complement terrestrial networks with unmanned aerial vehicles (UAVs), high-altitude platform stations (HAPS), and satellites, have been identified by 3GPP as a key enabler of nGB networks \cite{Jamshed2025CSM}. Among them, HAPS operates in the stratosphere at an altitude of 20--50~km, where its footprint is large enough to cover an entire metropolitan area \cite{kurt2021IEEEsnt, yadav2023IEEEWCM}. Two physical features make it particularly attractive for these areas. First, its high-probability line-of-sight (LoS) links make the millimeter-wave (mmWave) bands between 18 and 32~GHz recommended by the International Telecommunication Union (ITU) attractive \cite{ITU_Report_HAPS_mmWave_2000}. Second, its large body can host the massive antenna arrays needed at these frequencies \cite{kurt2021IEEEsnt}, whose energy consumption can be reduced by hybrid beamforming \cite{MendezRial2016Access}, and allows the transmit and receive arrays to be placed far apart, which provides the passive self-interference (SI) suppression required for full-duplex (FD) operation \cite{Smida2024ProcIEEE, EverettIEEEtwc2014}; compact terrestrial BSs cannot achieve this.

Although HAPS was initially envisioned as a means of providing connectivity in remote regions \cite{kurt2021IEEEsnt, Arum2023IEEETMC}, its role has evolved toward becoming an integral part of terrestrial 
networks, particularly in high-traffic metropolitan areas \cite{Shamsabadi2024LCOMM, Belmekki2024OJCOMS, Shamsabadi2026TWC, WRC23}. HAPS can take on various roles, namely, a super macro base station providing communication, computing, and caching services, an active relay station, and a passive reconfigurable intelligent surface~\cite{Alfattani2023VTM}. Among these roles, serving as an aerial relay for terrestrial users has attracted considerable research interest \cite{Yadav2027CCNC, HAPS_Relay_2023, Anjapuli2026VTC}. In~\cite{HAPS_Relay_2023}, the authors considered a HAPS that relays the uplink signals to a satellite while serving ground users on the same frequencies, and they proposed a null-broadening method that controls the directivity of the HAPS antenna to suppress its interference to these users. In~\cite{Yadav2027CCNC}, we showed that a HAPS relay can improve the rates of the CEUs of multiple terrestrial cells using low-complexity heuristic beamformers. In~\cite{Anjapuli2026VTC}, the authors designed the hybrid beamformers of a HAPS online with graph neural networks, which avoids solving an optimization problem for each channel realization. Similar to HAPS, UAVs can exploit favorable LoS propagation conditions and have been investigated as aerial BSs, FD relays, and 
users in mmWave and non-orthogonal multiple access (NOMA) networks \cite{zhu2022IEEETWC_multi_uav, zhu2020IEEEJSAC_uav_fd_relay}. However, UAV-based deployments require frequent beam tracking and 
trajectory control, and a large number of UAVs may be needed to provide coverage across a metropolitan area 
\cite{zhu2022IEEETWC_multi_uav}. In contrast, owing to its wide coverage and quasi-stationary nature, a single HAPS equipped with multiple beams can simultaneously serve the CEUs of multiple terrestrial cells, making it an attractive platform for enhancing cell-edge connectivity.

The gains of a HAPS relay further depend on two design choices, namely, the multiple access scheme and the resource allocation objective. Regarding the former, NOMA \cite{Belmekki2024ProcIEEE} is particularly well suited to the considered network, as it exploits the disparity in channel strengths between a cell-center user (CCU) and a CEU by superimposing their signals and enabling the CCU to decode the CEU's data through successive interference cancellation (SIC). Regarding the latter, energy efficiency (EE) is a key design objective of nGB networks \cite{ITU_M2160, Zappone2015FnT} and is particularly important in the considered network for two 
reasons. First, the FD-HAPS operates under a limited energy budget supported by solar power and onboard batteries \cite{kurt2021IEEEsnt}. Second, the circuit power consumption associated with the numerous radio-frequency (RF) chains and phase shifters at the terrestrial BSs and the FD-HAPS can be comparable to the transmit power \cite{MendezRial2016Access}. In addition to EE, ensuring fairness among CEUs is essential, particularly because conventional sum-rate maximization tends to favor CCUs with stronger channels while allocating only the minimum required rates to CEUs, as demonstrated in~\cite{Shamsabadi2024ICCW}.

Motivated by the above considerations, we propose an integrated terrestrial--non-terrestrial network in which a HAPS operating in FD mode serves as a decode-and-forward relay for the CEUs of multiple terrestrial cells. In the proposed network, the terrestrial mmWave BSs employ NOMA with hybrid beamforming to serve their users. The proposed network exploits the favorable propagation conditions and wide coverage of HAPS to mitigate the detrimental effects of ICI and blockage at the cell edge. To the best of our knowledge, this is the first work to investigate FD-HAPS-assisted relaying for mitigating ICI and blockage at the cell edge while jointly designing the hybrid beamformers at the terrestrial BSs and the HAPS to enhance EE while ensuring fairness among CEUs. The main contributions of this paper are as follows:
\begin{itemize}
\item We propose a novel wireless communication architecture 
that integrates HAPS, as an aerial relay, with terrestrial networks to enhance the 
rate performance of CEUs in a multi-cell downlink system. 
Leveraging its large surface area, the HAPS is equipped with 
massive antenna arrays and operates in FD mode to relay the 
CEU streams of multiple terrestrial cells over LoS links. 
Furthermore, NOMA is employed at the BSs and the HAPS to 
improve spectral efficiency. The system model also accounts 
for residual SI at the FD-HAPS, whose impact on EE is 
investigated.

\item We formulate an EE maximization problem that jointly 
optimizes the hybrid precoders at the BSs and the FD-HAPS, 
the hybrid combiner at the FD-HAPS, and the power allocation 
across sub-bands. The EE metric incorporates edge-fair 
throughput and total power consumption, including circuit 
power, subject to transmit-power and quality-of-service (QoS) 
constraints. To solve the resulting non-convex fractional 
program, we develop an algorithm combining Dinkelbach's 
method, alternating optimization (AO), and successive convex 
approximation (SCA), with a convergence guarantee. Furthermore, 
we exploit dual decomposition across sub-bands to enable 
parallel implementation.

\item We evaluate the proposed design against 
four benchmark schemes, including joint designs without HAPS, with orthogonal multiple access (OMA), and with a terrestrial FD relay. 
Numerical results demonstrate the effectiveness of FD-HAPS-assisted 
relaying in significantly enhancing CEU performance.
\end{itemize}

The remainder of the paper is organized as follows. Sections II 
and III present the system model and problem formulation, 
respectively. Section IV develops the proposed algorithm, 
Section V discusses the numerical results, and Section VI 
concludes the paper.


\textit{Nomenclature:} {We use bold uppercase letters to denote matrices and bold lowercase letters to denote vectors. $(\cdot)^T$, $(\cdot)^*$, and $(\cdot)^H$ stand for the transpose, complex conjugate, and Hermitian transpose, respectively. $\mathbb{C}$ denotes the set of complex numbers. $\abs{x}$ and $\phase x$ denote the absolute value and the phase of $x\in\mathbb{C}$, respectively, and $\norm{\mathbf{x}}_2$ is the Euclidean norm of vector $\mathbf{x}$. $[\mathbf{A}]_{i,j}$ denotes element $(i,j)$ of $\mathbf{A}$ and $[\mathbf{a}]_{i}$ denotes element $i$ of $\mathbf{a}$. $\otimes$ denotes the Kronecker product, $\mathbf{I}_M$ denotes the $M\times M$ identity matrix, $\mathbb{E}\{\cdot\}$ denotes the expectation, and $\mathcal{CN}(\mathbf{0},\sigma^2\mathbf{I})$ denotes the circularly symmetric complex Gaussian distribution with zero mean and covariance $\sigma^2\mathbf{I}$. $\mathfrak{R}\{x\}$ and $\mathfrak{I}\{x\}$ denote the real and imaginary parts of a complex scalar $x$, respectively.}

\begin{figure}[t]
\centerline{\includegraphics[width=1\linewidth]{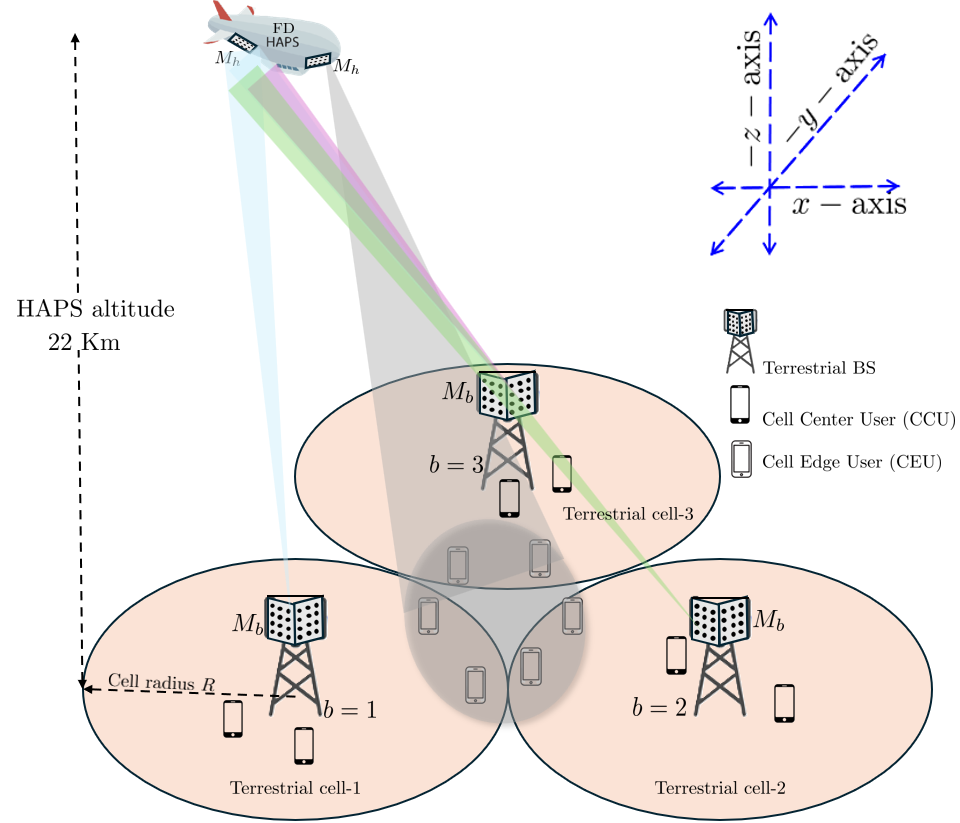}}
\caption{Illustration of the multi-cell integrated terrestrial-NTN with one FD-HAPS and $N=3$ terrestrial cells, each with a half-duplex BS serving $C=2$ NOMA clusters of one CCU and one CEU.}\label{fig:system_model}
\end{figure}	 
\section{System Model}
We consider an integrated HAPS-terrestrial multicell wireless communication system operating in an urban environment, as shown in Fig.~\ref{fig:system_model}. The system consists of one multi-antenna FD-HAPS placed at an altitude of 22 km from the ground and $N$ circular terrestrial cells, each of radius $R$, in a dense urban region. Each cell deploys a multi-antenna BS at the center. The BSs are indexed as $b \in \mathcal{N}=\{1, \ldots, N\}$. Each BS serves a set of $C$ clusters, $\mathcal{C} = \{1, \ldots, C\}$, in the downlink. Each cluster consists of two single-antenna users, namely, a CCU and a CEU, which are served via NOMA. The $C$ clusters of a cell operate in $C$ orthogonal sub-bands of equal bandwidth $B$ and, hence, do not interfere with each other, whereas the $C$ sub-bands are reused by all the BSs, i.e., cluster $c$ of every cell operates in sub-band $c$ and suffers from the ICI of cluster $c$ of the other cells. Therefore, we do not address the sub-band allocation; however, since the sub-bands share the total transmit power of each BS and of the FD-HAPS, the clusters are coupled and are designed jointly. We denote the CCU and the CEU of cluster $c$ of BS $b$ by $b_{c,k}$ with $k=1$ and $k=2$, respectively, and a generic BS by $m\in\mathcal{N}$. The FD-HAPS operates in FD mode and is equipped with $M_{\text{h}}$ antennas for transmission and $M_{\text{h}}$ antennas for reception. Each BS, in contrast, is equipped with $M_\text{b}$ antennas and operates in half-duplex mode. All the $N$ terrestrial cells are within the coverage area of the FD-HAPS, which relays the data of the CEUs of all the cells. The FD-HAPS serves $Q$ such $N$-cell configurations on orthogonal resources, each with an equal share of its transmit and circuit power; we focus on one of them. The system operates in the mmWave band, where the beamforming gain of large antenna arrays compensates for the high path loss and allows the BSs to serve their nearby users even over NLoS links caused by shadowing and blockage.

\subsection{Propagation and Channel Model}
We assume that each terrestrial BS employs a uniform planar array (UPA) with $M_{\text{b}}=M_{\text{b}_x}M_{\text{b}_z}$ antenna elements in the $x$--$z$ plane, where $M_{\text{b}_x}$ and $M_{\text{b}_z}$ are the numbers of elements along the $x$- and $z$-axes, respectively. The beam orientation is defined by a zenith angle $\theta \in [0, \pi]$, measured from the positive $z$-axis, and an azimuth angle $\varphi \in [0, 2\pi)$, measured from the positive $x$-axis, and it can be steered electronically by active antenna systems (AAS).
The overall BS antenna gain according to ITU \cite{ITU_M2101, Lin-Lin-Huang-Cola-Zhu-TSP-2019}{ and 3GPP \cite{3GPP_TR38901}} in dB is given as
\begin{equation}
    g_\text{b}(\theta, \varphi) = A_{\text{max}} - \min\{{A_\text{H}(\varphi) + A_\text{V}(\theta)}, A_\text{m}\},
\end{equation}
where $A_{\text{max}}$ and $A_\text{m}$ denote the maximum directional gain and maximum side-lobe level of the antenna array elements, respectively. $A_\text{V}(\theta)$ and $A_\text{H}(\varphi)$ denote the relative patterns in vertical and horizontal planes, respectively, and are given as  
\begin{eqnarray}
A_\text{V}(\theta) = \min\Bigg\{12\Big(\frac{90-\theta}{\theta_{3\text{dB}}}\Big)^2, A_\text{m}\Bigg\},\\
A_\text{H}(\varphi) = \min\Bigg\{12\Big(\frac{90-\varphi}{\varphi_{3\text{dB}}}\Big)^2, A_\text{m}\Bigg\},
\end{eqnarray} 
where $\theta_{3\text{dB}}$ and $\varphi_{3\text{dB}}$ denote the 3 dB beamwidths of the BS antenna radiation patterns in the vertical and horizontal planes, respectively, and all angles in the antenna patterns are in degrees. 

Similarly, the FD-HAPS employs two UPAs, one for reception and one for transmission, each with $M_{\text{h}}=M_{\text{h}_x}M_{\text{h}_y}$ elements in the $x$--$y$ plane, where $M_{\text{h}_x}$ and $M_{\text{h}_y}$ are the numbers of elements along the $x$- and $y$-axes, respectively. The overall antenna gain for the HAPS according to ITU \cite{ITU_M2101, Lin-Lin-Huang-Cola-Zhu-TSP-2019} in dB is given as
\begin{equation}
    g_\text{h}(\theta, \varphi) = G_{\text{max}} - \min\{{G_x(\theta, \varphi) + G_y(\theta, \varphi)}, G_\text{m}\},
\end{equation}
where $G_{\text{max}}$ and $G_m$ denote the maximum directional gain and maximum side-lobe level of the antenna array elements, respectively. \predisplaypenalty=0 \interdisplaylinepenalty=0 $G_x(\theta, \varphi)$ and $G_y(\theta, \varphi)$ denote the relative patterns in the $x$--$z$ and $y$--$z$ planes, respectively, and are given by  
\begin{eqnarray}
G_x{(\theta, \varphi)} = \min\Bigg\{12\Big(\frac{{\arctan(\tan(\theta)\cos(\varphi))}}{\varphi^x_{3\text{dB}}}\Big)^2, G_\text{m}\Bigg\},\\
G_y{(\theta, \varphi)} = \min\Bigg\{12\Big(\frac{\arctan(\tan(\theta)\sin(\varphi))}{\varphi^y_{3\text{dB}}}\Big)^2, G_\text{m}\Bigg\},
\end{eqnarray}\predisplaypenalty=10000 \interdisplaylinepenalty=2500 
where $\varphi^x_{3\text{dB}}$ and $\varphi^y_{3\text{dB}}$ denote the 3 dB beamwidths of the HAPS antenna radiation patterns in the $x$--$z$ and $y$--$z$ planes, respectively, and $\arctan(\tan(\theta)\cos(\varphi))$ and $\arctan(\tan(\theta)\sin(\varphi))$ are the projections onto these planes of the angle between the direction $(\theta,\varphi)$ and the boresight of the downward-facing HAPS arrays.

In the mmWave band, the terrestrial radio wave channels are expected to have limited scattering; hence, a sparse geometric multipath channel model \cite{alkhateeb2015twc} with $L$ scatterers is adopted to represent the channels in this paper. Under this model, the channel vector $\mathbf{h}_{m, b_{c,k}}\in \mathbb{C}^{M_\text{b}\times 1}$ between BS $m\in\mathcal{N}$ and user $b_{c,k}$ is expressed as
\begin{IEEEeqnarray}{rCl}
\mathbf{h}_{m,b_{c,k}} &=& \sqrt{\frac{1}{L}}\sum_{i=1}^L\sqrt{g_{\text{b}}\big(\theta^{i}_{m,b_{c,k}}, \varphi^{i}_{m,b_{c,k}}\big)}\,\rho^i_{m,b_{c,k}}\nonumber\\
&& \times\:\mathbf{a}_{\text{b}}\big(\theta^{i}_{m,b_{c,k}}, \varphi^{i}_{m,b_{c,k}}\big),
\end{IEEEeqnarray}
where $\theta^{i}_{m,b_{c,k}}$ and $\varphi^{i}_{m,b_{c,k}}$ denote the zenith and azimuth angles of departure (AoDs) of path $i$, respectively, $\rho^i_{m,b_{c,k}}$ is the complex gain of path $i$, including its path loss, and $g_{\text{b}}(\cdot)$ is the BS antenna gain given above, converted to linear scale. Further, $\mathbf{a}_{\text{b}}(\theta, \varphi)=\mathbf{a}_{\text{H}}(\theta, \varphi)\otimes\mathbf{a}_{\text{V}}(\theta)\in\mathbb{C}^{M_\text{b}\times 1}$ denotes the BS array response vector, where $\mathbf{a}_{\text{H}}(\theta, \varphi)$ and $\mathbf{a}_{\text{V}}(\theta)$ are the horizontal and vertical steering vectors of the UPA, respectively, expressed as
\begin{equation}
\mathbf{a}_{\text{H}}(\theta, \varphi)=\big[1, e^{j\varpi\sin\theta\cos\varphi},\ldots, e^{j(M_{\text{b}_x}-1)\varpi\sin\theta\cos\varphi}\big]^T,
\end{equation}
\begin{equation}
\mathbf{a}_{\text{V}}(\theta) = \big[1, e^{j\varpi\cos\theta},\ldots, e^{j(M_{\text{b}_z}-1)\varpi\cos\theta}\big]^T,
\end{equation}
where $\varpi\triangleq 2\pi d/\lambda$, and $d$ and $\lambda$ denote the antenna spacing and the wavelength, respectively.

In the mmWave frequency band, the aerial radio wave channel can be expressed as the superposition of the dominant LoS propagation component and a set of NLoS components with $L$ scatterers. Under this channel model, the channel vector $\mathbf{h}_{\text{h},b_{c,k}} \in \mathbb{C}^{M_{\text{h}} \times 1}$ between the HAPS and user $b_{c,k}$ can be expressed as \cite{Lin-Lin-Huang-Cola-Zhu-TSP-2019}
\begin{equation}
\mathbf{h}_{\text{h},b_{c,k}} = \sum_{i=0}^{L} c_i\sqrt{g_{\text{h}}\big(\bm{\psi}^{i}_{\text{h},b_{c,k}}\big)}\,\rho^i_{\text{h},b_{c,k}}\,\mathbf{a}_{\text{h}}\big(\bm{\psi}^{i}_{\text{h},b_{c,k}}\big),
\end{equation}
where $i=0$ denotes the LoS path, $c_0=1$ and $c_i=1/\sqrt{L}$ for $i\geq 1$, $\bm{\psi}^{i}_{\text{h},b_{c,k}}=(\theta^{i}_{\text{h},b_{c,k}}, \varphi^{i}_{\text{h},b_{c,k}})$ collects the zenith and azimuth AoDs of path $i$, and we write $g(\bm{\psi})$ and $\mathbf{a}(\bm{\psi})$ for $g(\theta,\varphi)$ and $\mathbf{a}(\theta,\varphi)$ for brevity; $\rho^i_{\text{h},b_{c,k}}$ is the complex gain of path $i$, including its path loss, and $g_{\text{h}}(\cdot)$ is the HAPS antenna gain given above, converted to linear scale. Both UPAs of the FD-HAPS have the same geometry; hence, their array response vector is $\mathbf{a}_{\text{h}}(\theta, \varphi)=\mathbf{a}_x(\theta, \varphi)\otimes\mathbf{a}_y(\theta, \varphi)\in\mathbb{C}^{M_{\text{h}}\times 1}$, where the $x$-axis and $y$-axis steering vectors are expressed as
\begin{IEEEeqnarray*}{rCl}
\mathbf{a}_x(\theta, \varphi) &=& \big[1, e^{j\varpi\sin\theta\cos\varphi},\ldots, e^{j(M_{\text{h}_x}-1)\varpi\sin\theta\cos\varphi}\big]^T,\\
\mathbf{a}_y(\theta, \varphi) &=& \big[1, e^{j\varpi\sin\theta\sin\varphi},\ldots, e^{j(M_{\text{h}_y}-1)\varpi\sin\theta\sin\varphi}\big]^T.
\end{IEEEeqnarray*}

Similarly, the channel matrix $\mathbf{H}_{b,\text{h}} \in \mathbb{C}^{M_{\text{b}}\times M_{\text{h}}}$ between BS $b$ and FD-HAPS can be expressed as
\begin{equation}\label{eq:ch_BS_2_HIBS}
\mathbf{H}_{b,\text{h}} = \sum_{i=0}^{L} c_i\sqrt{g_{\text{h}}\big(\bm{\psi}^{\text{r},i}_{b,\text{h}}\big)g_{\text{b}}\big(\bm{\psi}^{\text{t},i}_{b,\text{h}}\big)}\,\rho^i_{b,\text{h}}\mathbf{A}_i,
\end{equation}
where $\mathbf{A}_i = \mathbf{a}_{\text{b}}(\bm{\psi}^{\text{t},i}_{b,\text{h}})\,\mathbf{a}^{H}_{\text{h}}(\bm{\psi}^{\text{r},i}_{b,\text{h}})$, and $\bm{\psi}^{\text{t},i}_{b,\text{h}}$ and $\bm{\psi}^{\text{r},i}_{b,\text{h}}$ collect the zenith and azimuth AoDs at BS $b$ and angles of arrival at the FD-HAPS, respectively, of path $i$, with $i=0$ denoting the LoS path.

\begin{figure}[t]
\centering
\includegraphics[width=0.8\linewidth]{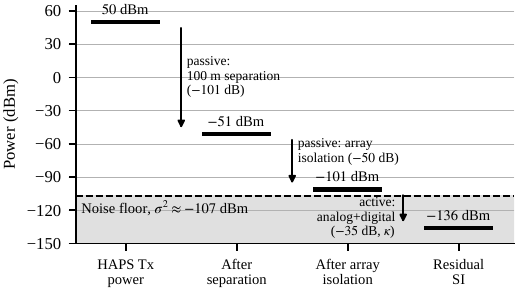}
\caption{SI power levels at the FD-HAPS receiver after passive and active suppression~\cite{EverettIEEEtwc2014, duarte2012IEEEtwc}.}\label{fig:SI_levels}
\end{figure}

At an altitude of 22 km, there are no reflectors; hence, the SI channel between the transmit and receive arrays of the FD-HAPS is dominated by their LoS path. A separation of 100 m between the arrays satisfies the far-field condition at 28 GHz; thus, the SI channel $\mathbf{H}_{\text{SI}}\in\mathbb{C}^{M_{\text{h}}\times M_{\text{h}}}$ from the transmit array to the receive array can be expressed as
\begin{equation}\label{eq:SI_channel}
\mathbf{H}_{\text{SI}} = \sqrt{g_{\text{h}}\big(\bm{\psi}^{\text{r}}_{\text{SI}}\big)g_{\text{h}}\big(\bm{\psi}^{\text{t}}_{\text{SI}}\big)}\,\rho_{\text{SI}}\,\mathbf{a}_{\text{h}}\big(\bm{\psi}^{\text{r}}_{\text{SI}}\big)\mathbf{a}^{H}_{\text{h}}\big(\bm{\psi}^{\text{t}}_{\text{SI}}\big),
\end{equation}
where $\rho_{\text{SI}}$ is the complex gain of the LoS path, including the free-space path loss over the array separation, and $\bm{\psi}^{\text{t}}_{\text{SI}}$ and $\bm{\psi}^{\text{r}}_{\text{SI}}$ are the AoD and the angle of arrival of this path. As illustrated in Fig.~\ref{fig:SI_levels}, the 100 m separation (about 101 dB of free-space path loss at 28 GHz) and the directional arrays (about 50 dB) provide substantial passive suppression \cite{EverettIEEEtwc2014}, and analog and digital cancellation provide a further suppression of about 35 dB \cite{duarte2012IEEEtwc}, which brings the SI from the 50 dBm transmit power below the noise floor of about $-107$ dBm. However, practical SI cancellation is imperfect owing to hardware impairments and channel estimation errors \cite{riihonen2011IEEEtsp, roberts2021IEEEWCM_fd_mmw}. Therefore, instead of ignoring SI, we model the residual SI after active cancellation by scaling the SI power by the residual SI factor $\kappa\in[0,1]$, where $\kappa=0$ corresponds to perfect SI cancellation and larger values of $\kappa$ correspond to weaker cancellation \cite{riihonen2011IEEEtsp}.

\subsection{Signal Model}
Consider that in transmission time slot $t$, BS $b$ serves its $C$ clusters simultaneously via NOMA, where cluster $c$, which consists of CCU $b_{c,1}$ and CEU $b_{c,2}$, is served on sub-band $c$. The data stream of each CEU, i.e., $s_{b_{c,2}}[t]$, is relayed to it via FD-HAPS, which offers LoS links to the CEUs. Each BS employs the hybrid beamforming architecture \cite{alkhateeb2015twc} with $(C+1)$ RF chains. Since analog beamformers are frequency-flat, each BS dedicates one RF chain to each cluster, steered towards its CCU, and one RF chain, shared by all the sub-bands, steered towards the FD-HAPS. Hence, BS $b$ applies the $M_{\text{b}}\times (C+1)$ RF precoder $\mathbf{F}^{\text{RF}}_b=[\mathbf{f}^{\text{RF}}_{b,1}, \ldots, \mathbf{f}^{\text{RF}}_{b,C}, \mathbf{f}^{\text{RF}}_{b,\text{h}}]$. On sub-band $c$, it uses the two RF chains $\mathbf{F}^{\text{RF}}_{b,c}\triangleq[\mathbf{f}^{\text{RF}}_{b,c}, \mathbf{f}^{\text{RF}}_{b,\text{h}}]$ and the $2\times 2$ baseband precoder $\mathbf{F}^{\text{BB}}_{b,c} = [\mathbf{f}^{\text{BB}}_{b_{c,1}}, \mathbf{f}^{\text{BB}}_{b_{c,2}}]$, where $\mathbf{f}^{\text{BB}}_{b_{c,k}}\in\mathbb{C}^{2\times 1}$ is the baseband precoder of user $b_{c,k}$, $k\in\{1,2\}$. Hence, the signal transmitted by BS $b$ on sub-band $c$ is
\begin{equation}
\mathbf{x}_{b,c}[t] = \mathbf{F}^{\text{RF}}_{b,c}\sum_{k=1}^{2}\mathbf{f}^{\text{BB}}_{b_{c,k}}s_{b_{c,k}}[t],
\end{equation}
where $s_{b_{c,k}}[t]$ is the data symbol of user $b_{c,k}$ with unit average power, i.e., $\mathbb{E}\{|s_{b_{c,k}}[t]|^2\}=1$. The received signal at the FD-HAPS on sub-band $c$ is given as
\begin{equation}
\mathbf{y}_{\text{h},c}[t] = \sum_{m=1}^{N}\big(\mathbf{H}^{c}_{m,\text{h}}\big)^H\mathbf{x}_{m,c}[t] + \sqrt{\kappa}\,\mathbf{H}^{c}_{\text{SI}}\mathbf{x}_{\text{h},c}[t] + \mathbf{n}_{\text{h},c}[t],
\end{equation}
where $\mathbf{H}^{c}_{m,\text{h}}$ and $\mathbf{H}^{c}_{\text{SI}}$ are BS $m$ to HAPS and SI channels on sub-band $c$, respectively, which follow \eqref{eq:ch_BS_2_HIBS} and \eqref{eq:SI_channel} with the same path angles for all the sub-bands, $\mathbf{x}_{\text{h},c}[t]$ is the signal transmitted by the FD-HAPS on sub-band $c$, which is given in \eqref{eq:x_HAPS}, $\sqrt{\kappa}\,\mathbf{H}^{c}_{\text{SI}}\mathbf{x}_{\text{h},c}[t]$ is the residual SI, and $\mathbf{n}_{\text{h},c}[t]\sim\mathcal{CN}(\mathbf{0},\sigma_{\text{h}}^2\mathbf{I}_{M_{\text{h}}})$ is the additive white Gaussian noise (AWGN) at the FD-HAPS.

The FD-HAPS employs a hybrid combiner with $N$ RF chains, one steered towards each BS, shared by all the sub-bands. Let $\mathbf{W}_{\text{RF}} = [\mathbf{w}_{\text{RF},1}, \ldots, \mathbf{w}_{\text{RF},N}]$ be the $M_{\text{h}}\times N$ RF combiner, and let $\mathbf{w}_{\text{BB},b_c}\in\mathbb{C}^{N\times 1}$ be the baseband combiner used to retrieve the CEU stream $s_{b_{c,2}}$ on sub-band $c$. The hybrid combiner of stream $s_{b_{c,2}}$ is thus $\mathbf{w}_{b_c} \triangleq \mathbf{W}_{\text{RF}}\mathbf{w}_{\text{BB},b_c}$, and we collect all the baseband combiners in $\mathbf{W}_{\text{BB}}=\{\mathbf{w}_{\text{BB},b_c}\}_{b,c}$.

On each sub-band $c$, the FD-HAPS decodes the CEU streams of the $N$ BSs via SIC \cite{Belmekki2024ProcIEEE}, i.e., it decodes them in decreasing order of the BS-to-HAPS channel gains and removes each decoded stream from $\mathbf{y}_{\text{h},c}[t]$ before decoding the next one. Let $\pi_c(b)\in\mathcal{N}$ denote the decoding position of BS $b$ on sub-band $c$, and let $\mathcal{U}_{b,c}=\{m\in\mathcal{N}: \pi_c(m)>\pi_c(b)\}$ denote the set of BSs whose CEU streams are decoded after that of BS $b$. The CCU streams of all the BSs are treated as interference, and so is the residual SI, since the forwarded symbols $s_{m_{c,2}}[t-\delta]$ are independent of those received in slot $t$. Hence, the received signal-to-interference-plus-noise ratio (SINR) of the CEU stream $s_{b_{c,2}}$ at the FD-HAPS can be expressed as
\begin{equation}\label{eq:SINR_HAPS}
\gamma^{\text{h}}_{b_c} = \frac{\abs{\mathbf{w}^H_{b_c}\big(\mathbf{H}^{c}_{b,\text{h}}\big)^H\mathbf{F}^{\text{RF}}_{b,c}\mathbf{f}^{\text{BB}}_{b_{c,2}}}^2}{I^{\text{h}}_{b_c} + \sigma_{\text{h}}^2\norm{\mathbf{w}_{b_c}}_2^2},
\end{equation}
where
\begingroup\interdisplaylinepenalty=0
\begin{IEEEeqnarray}{rCl}
I^{\text{h}}_{b_c} &=& \underbrace{\sum_{m=1}^{N}\abs{\mathbf{w}^H_{b_c}\big(\mathbf{H}^{c}_{m,\text{h}}\big)^H\mathbf{p}_{m_{c,1}}}^2}_{\text{CCU streams}}+ \underbrace{\sum_{m\in\mathcal{U}_{b,c}}\abs{\mathbf{w}^H_{b_c}\big(\mathbf{H}^{c}_{m,\text{h}}\big)^H\mathbf{p}_{m_{c,2}}}^2}_{\text{CEU streams decoded later}}\nonumber\\
&& +\: \underbrace{\kappa\sum_{m=1}^{N}\abs{\mathbf{w}^H_{b_c}\mathbf{H}^{c}_{\text{SI}}\mathbf{q}_{m_c}}^2}_{\text{residual SI}}, \label{eq:I_HAPS}
\end{IEEEeqnarray}\endgroup
where $\mathbf{p}_{m_{c,k}}\triangleq\mathbf{F}^{\text{RF}}_{m,c}\mathbf{f}^{\text{BB}}_{m_{c,k}}$ and $\mathbf{q}_{m_c}\triangleq\mathbf{G}^{\text{RF}}_{c}\mathbf{g}^{\text{BB}}_{m_c}$ are the hybrid precoders of streams $s_{m_{c,k}}$ at BS $m$ and $s_{m_{c,2}}$ at the FD-HAPS, respectively, and $\mathbf{G}^{\text{RF}}_{c}$ and $\mathbf{g}^{\text{BB}}_{m_c}$ are the RF and baseband precoders of the FD-HAPS on sub-band $c$ defined below.

The FD-HAPS, using the NOMA approach, concurrently transmits on each sub-band $c$ a composite signal, which is the superposition of the $N$ decoded CEU streams of that sub-band. The FD-HAPS employs the hybrid beamforming architecture with $NC$ RF chains, one per CEU \cite{alkhateeb2015twc}, i.e., the $M_{\text{h}}\times NC$ RF precoder $\mathbf{G}^{\text{RF}}=[\mathbf{g}^{\text{RF}}_{1_1}, \ldots, \mathbf{g}^{\text{RF}}_{N_C}]$, where $\mathbf{g}^{\text{RF}}_{b_c}$ steers a beam towards CEU $b_{c,2}$. On sub-band $c$, it uses the RF chains $\mathbf{G}^{\text{RF}}_{c}\triangleq[\mathbf{g}^{\text{RF}}_{1_c}, \ldots, \mathbf{g}^{\text{RF}}_{N_c}]$ and the $N\times N$ baseband precoder $\mathbf{G}^{\text{BB}}_c = [\mathbf{g}^{\text{BB}}_{1_c}, \ldots, \mathbf{g}^{\text{BB}}_{N_c}]$, where $\mathbf{g}^{\text{BB}}_{b_c}\in\mathbb{C}^{N\times 1}$ is the baseband precoder of CEU $b_{c,2}$. The signal transmitted by the FD-HAPS on sub-band $c$ is expressed as
\begin{equation}\label{eq:x_HAPS}
\mathbf{x}_{\text{h},c}[t] = \mathbf{G}^{\text{RF}}_{c}\sum_{m=1}^{N}\mathbf{g}^{\text{BB}}_{m_c}s_{m_{c,2}}[t-\delta],
\end{equation}
where $\delta$ accounts for the processing delay at the FD-HAPS \cite{riihonen2011IEEEtsp}. The CEU receives the signal of the FD-HAPS together with the signals transmitted by all the BSs on sub-band $c$. Since the symbol $s_{b_{c,2}}[t]$ transmitted by BS $b$ differs from the symbol $s_{b_{c,2}}[t-\delta]$ forwarded by the FD-HAPS, the CEU cannot combine them coherently within a time slot; hence, the BS signals, which are attenuated by shadowing and blockages but not necessarily negligible, are treated as interference. Thus, the received signal at CEU $b_{c,2}$ is expressed as
\begin{equation}
r_{b_{c,2}}[t] = \mathbf{h}^H_{\text{h},b_{c,2}}\mathbf{x}_{\text{h},c}[t] + \sum_{m=1}^{N}\mathbf{h}^H_{m,b_{c,2}}\mathbf{x}_{m,c}[t] + n_{b_{c,2}}[t],
\end{equation}
where $n_{b_{c,k}}[t]\sim\mathcal{CN}(0,\sigma^2_{b_{c,k}})$ is the AWGN at user $b_{c,k}$. Since the HAPS-to-CEU channel gains are similar, SIC at the CEUs is not reliable; hence, each CEU decodes its data by treating the other CEU streams on its sub-band as interference. The received SINR of CEU $b_{c,2}$ is thus expressed as
\begin{equation}\label{eq:gamma_edge}
\gamma_{b_{c,2}} = \frac{\abs{\mathbf{h}^H_{\text{h},b_{c,2}}\mathbf{q}_{b_c}}^2}{I_{b_{c,2}}},
\end{equation}
where
\begin{equation}\label{eq:SINR_edge}
I_{b_{c,2}} = \underbrace{\sum_{m\neq b}\abs{\mathbf{h}^H_{\text{h},b_{c,2}}\mathbf{q}_{m_c}}^2}_{\text{from FD-HAPS}} + \underbrace{\sum_{m=1}^{N}\sum_{k=1}^{2}\abs{\mathbf{h}^H_{m,b_{c,2}}\mathbf{p}_{m_{c,k}}}^2}_{\text{from BSs}} + \sigma^2_{b_{c,2}}
\end{equation}
is the interference-plus-noise power at CEU $b_{c,2}$.

Next, we consider the received signal at CCU $b_{c,1}$ as
\begin{equation}
r_{b_{c,1}}[t] = \sum_{m=1}^{N}\mathbf{h}^H_{m,b_{c,1}}\mathbf{x}_{m,c}[t] + \mathbf{h}^H_{\text{h},b_{c,1}}\mathbf{x}_{\text{h},c}[t] + n_{b_{c,1}}[t].
\end{equation}
Following the NOMA principle, CCU $b_{c,1}$ first decodes the CEU stream $s_{b_{c,2}}[t]$ and removes it from $r_{b_{c,1}}[t]$ via SIC, and then decodes its own signal. Moreover, since CCU $b_{c,1}$ has already decoded $s_{b_{c,2}}[t-\delta]$ in time slot $t-\delta$, it also removes the FD-HAPS signal intended for its own CEU. Let
\begin{equation}\label{eq:Omega}
I_{b_{c,1}} = \underbrace{\sum_{m\neq b}\sum_{k=1}^{2}\abs{\mathbf{h}^H_{m,b_{c,1}}\mathbf{p}_{m_{c,k}}}^2}_{\text{ICI from other BSs}} + \underbrace{\sum_{m\neq b}\abs{\mathbf{h}^H_{\text{h},b_{c,1}}\mathbf{q}_{m_c}}^2}_{\text{from FD-HAPS}} + \sigma^2_{b_{c,1}}
\end{equation}
denote the interference-plus-noise power at CCU $b_{c,1}$. Then, the SINRs at CCU $b_{c,1}$ to decode the CEU stream and its own signal are, respectively, expressed as
\begin{IEEEeqnarray}{rCl}
\gamma_{b_{c,1\rightarrow 2}} &=& \frac{\abs{\mathbf{h}^H_{b,b_{c,1}}\mathbf{p}_{b_{c,2}}}^2}{\abs{\mathbf{h}^H_{b,b_{c,1}}\mathbf{p}_{b_{c,1}}}^2 + I_{b_{c,1}}},\IEEEyesnumber\IEEEyessubnumber*\label{eq:SINR_near_SIC}\\
\gamma_{b_{c,1}} &=& \frac{\abs{\mathbf{h}^H_{b,b_{c,1}}\mathbf{p}_{b_{c,1}}}^2}{I_{b_{c,1}}}.\label{eq:SINR_near}
\end{IEEEeqnarray}
The CEU stream must be decoded at the CCU for SIC, at the FD-HAPS before it is forwarded, and at the CEU itself. Therefore, the achievable rates of CCU $b_{c,1}$ and CEU $b_{c,2}$ can be expressed, respectively, as
\begin{IEEEeqnarray}{rCl}
R_{b_{c,1}} &=& \log_2\big(1+\gamma_{b_{c,1}}\big),\IEEEyesnumber\IEEEyessubnumber*\label{eq:rate_near_UEs}\\
R_{b_{c,2}} &=& \log_2\big(1+\min\{\gamma_{b_{c,1\rightarrow 2}}, \gamma^{\text{h}}_{b_c}, \gamma_{b_{c,2}}\}\big). \label{eq:rate_edge_UEs}
\end{IEEEeqnarray}

\section{Problem Formulation}
In this work, we seek a joint hybrid beamforming and power allocation design that enhances the system EE while ensuring fairness among CEUs. To this end, we formulate an optimization problem that jointly determines the hybrid precoders at the BSs and the FD-HAPS, the hybrid combiner at the FD-HAPS, and the transmit-power allocation across the clusters, subject to transmit-power and QoS constraints.

\textit{Power consumption model:} Following \cite{MendezRial2016Access, Zappone2015FnT}, the total power consumed by the $N$ BSs and the FD-HAPS is modeled as
\begin{equation}\label{eq:EE_Ptot}
P_{\text{tot}} = \frac{1}{\varrho_{\text{b}}}\sum_{b=1}^{N}\sum_{c=1}^{C}p_{b,c} + \frac{1}{\varrho_{\text{h}}}\sum_{c=1}^{C}p_{\text{h},c} + P_{\text{c}},
\end{equation}
where $p_{b,c}\triangleq\sum_{k=1}^{2}\norm{\mathbf{F}_{b,c}^{\text{RF}}\mathbf{f}_{b_{c,k}}^{\text{BB}}}_2^2$ and $p_{\text{h},c}\triangleq\sum_{b=1}^{N}\norm{\mathbf{G}_{c}^{\text{RF}}\mathbf{g}_{b_c}^{\text{BB}}}_2^2$ are the transmit powers of BS $b$ and the FD-HAPS on sub-band $c$, respectively, $\varrho_{\text{b}}\in(0,1]$ and $\varrho_{\text{h}}\in(0,1]$ are the power-amplifier efficiencies of the BSs and the FD-HAPS, respectively, and $P_{\text{c}}$ is the circuit power, which does not depend on the baseband precoders. For the fully connected hybrid architectures in Section~II-B, $P_{\text{c}}$ can be expressed as
\begin{IEEEeqnarray}{rCl}\label{eq:EE_Pc}
P_{\text{c}} &=& N\big(P_{\text{b},0} + (C+1)P_{\text{RF}} + (C+1)M_{\text{b}}P_{\text{PS}}\big)\nonumber\\
&& +\: \frac{1}{Q}\big(P_{\text{h},0} + N(C+1)P_{\text{RF}} + N(C+1)M_{\text{h}}P_{\text{PS}}\big),
\end{IEEEeqnarray}
where $P_{\text{b},0}$ and $P_{\text{h},0}$ are the static powers of each BS and of the communication payload of the FD-HAPS, respectively, $P_{\text{RF}}$ and $P_{\text{PS}}$ are the powers consumed by one RF chain and one phase shifter, respectively, and the FD-HAPS has $N(C+1)$ RF chains ($N$ receive and $NC$ transmit).

\textit{Edge-fair utility:} To improve the rates of all the CEUs, we introduce the auxiliary variable $\vartheta$, which represents the minimum CEU rate over all the cells and clusters, i.e., $\vartheta \leq R_{b_{c,2}}$, $\forall b,c$, and define the edge-fair throughput as
\begin{equation}\label{eq:EE_utility}
U_{\mu}(\vartheta) = \sum_{b=1}^{N}\sum_{c=1}^{C} R_{b_{c,1}} + NC\mu\vartheta,
\end{equation}
where $\mu\geq 0$ is a weight that trades the CCU throughput off against the CEU fairness. Since every CEU rate is lower-bounded by $\vartheta$, maximizing $U_{\mu}$ raises the rates of all the CEUs jointly.

\textit{Energy efficiency:} The EE of the system is defined as the edge-fair throughput delivered per unit of consumed power, i.e.,
\begin{equation}\label{eq:EE_def}
\eta_{\text{EE}} \triangleq \frac{B\, U_{\mu}(\vartheta)}{P_{\text{tot}}},
\end{equation}
which is measured in bits/Joule, since $B\, U_{\mu}(\vartheta)$ is a throughput in bits/s and $P_{\text{tot}}$ is a power in W. Unlike the sum rate, the EE also accounts for the circuit power of the RF chains and phase shifters of the hybrid arrays, which is comparable to the transmit power. Accordingly, the EE maximization problem can be formulated as
\begin{IEEEeqnarray*}{lcl}\label{eq:Orig_P1}
&\underset{\substack{\mathcal{F}^{\text{RF}}, \mathcal{F}^{\text{BB}}, \mathbf{G}^{\text{RF}},\\ \mathcal{G}^{\text{BB}}, \mathbf{W}_{\text{RF}}, \mathbf{W}_{\text{BB}}, \vartheta}}{\text{maximize}}\,\, & \eta_{\text{EE}} \IEEEyesnumber \IEEEyessubnumber* \label{eq:P1_Obj}\\
&\text{s.t.} & R_{b_{c,2}}\geq \vartheta, \,\forall b,c, \label{eq:P1_far_user_rate_constr}\\
&& \vartheta \geq r^{\text{CEU}}_{\text{QoS}}, \label{eq:P1_qos_edge}\\
&& R_{b_{c,1}} \geq r^{\text{CCU}}_{\text{QoS}}, \, \forall b,c, \label{eq:P1_qos_near}\\
&& \abs{[\mathbf{F}_b^{\text{RF}}]_{i,j}}^2 = \frac{1}{M_{\text{b}}},\, \forall i, j, b, \label{eq:P1_BS_const_mod_constr}\\
&& \abs{[\mathbf{G}^{\text{RF}}]_{i,j}}^2 = \frac{1}{M_{\text{h}}}, \, \forall i, j, \label{eq:P1_HIBS_const_mod_constr}\\
&& \abs{[\mathbf{W}_{\text{RF}}]_{i,j}}^2 = \frac{1}{M_{\text{h}}},\, \forall i,j,\label{eq:P1_HIBS_combiner_const_mod_constr}\\
&& \textstyle\sum_{c=1}^{C}p_{b,c} \leq P_{\text{max},b},\, \forall b, \label{eq:P1_BS_mat_product_constr}\\
&& \textstyle\sum_{c=1}^{C}p_{\text{h},c} \leq P_{\text{max, h}}/Q,\label{eq:P1_HIBS_mat_product_constr}
\end{IEEEeqnarray*}
where $\mathcal{F}^{\text{RF}} = \{\mathbf{F}^{\text{RF}}_b\}_{b=1}^{N}$, $\mathcal{F}^{\text{BB}}=\{\mathbf{F}^{\text{BB}}_{b,c}\}_{b,c}$, and $\mathcal{G}^{\text{BB}}=\{\mathbf{G}^{\text{BB}}_{c}\}_{c=1}^{C}$ collect the RF and baseband precoders of the BSs and the baseband precoders of the FD-HAPS, respectively; $B$ is the bandwidth of each sub-band; and $P_{\text{max},b}$ and $P_{\text{max, h}}$ denote the maximum total transmit powers of BS $b$ and the FD-HAPS over all the sub-bands, respectively. For $\mu>0$, constraint \eqref{eq:P1_far_user_rate_constr} makes $\vartheta$ the minimum CEU rate at the optimum, and constraints \eqref{eq:P1_qos_edge} and \eqref{eq:P1_qos_near} ensure that each CEU and each CCU get minimum rates of $r^{\text{CEU}}_{\text{QoS}}$ and $r^{\text{CCU}}_{\text{QoS}}$ bits/s/Hz, respectively. Constraints \eqref{eq:P1_BS_const_mod_constr}--\eqref{eq:P1_HIBS_combiner_const_mod_constr} are the constant-modulus constraints of the phase shifters, and constraints \eqref{eq:P1_BS_mat_product_constr} and \eqref{eq:P1_HIBS_mat_product_constr} limit the total transmit powers of the BSs and the FD-HAPS, which are shared by all the clusters; hence, the power allocation across the clusters is optimized jointly with the beamformers, and the sub-bands are coupled through these constraints and through $\vartheta$.

\section{Proposed Solution}
\interdisplaylinepenalty=0 
The problem \eqref{eq:Orig_P1} is a non-convex optimization problem because the objective function \eqref{eq:P1_Obj} is non-concave and constraints \eqref{eq:P1_far_user_rate_constr}--\eqref{eq:P1_HIBS_combiner_const_mod_constr} define a non-convex set; therefore, an optimal solution is generally challenging to obtain. In particular, the design of the hybrid precoders at the BSs and FD-HAPS is extremely challenging due to the matrix products in \eqref{eq:P1_BS_mat_product_constr} and \eqref{eq:P1_HIBS_mat_product_constr} and the constant-modulus constraints \eqref{eq:P1_BS_const_mod_constr}--\eqref{eq:P1_HIBS_combiner_const_mod_constr}. Therefore, we choose a simplified approach to acquiring the RF precoders and combiner, in which the phases of the RF beamformers are matched to the phases of the corresponding channels. Using this approach, the RF precoder of BS $b$ towards the CCU of cluster $c$ is matched to the channel of that CCU, and the RF precoder of BS $b$ towards the FD-HAPS is matched to the LoS path of $\mathbf{H}^{c}_{b,\text{h}}$, whose angles are the same for all the sub-bands, i.e.,
\begin{IEEEeqnarray}{rCl}
[\mathbf{f}^{\text{RF}}_{b,c}]_i &=& \frac{1}{\sqrt{M_{\text{b}}}}e^{j\phase [\mathbf{h}_{b,b_{c,1}}]_i},\quad \forall i, b, c, \IEEEyesnumber\IEEEyessubnumber*\label{eq:RF_precoder_near_users}\\
\mathbf{f}^{\text{RF}}_{b,\text{h}} &=& \frac{1}{\sqrt{M_{\text{b}}}}\mathbf{a}_{\text{b}}(\theta^{\text{t},0}_{b,\text{h}}, \varphi^{\text{t},0}_{b,\text{h}}),\quad \forall b. \label{eq:RF_precoder_BS_HAPS}
\end{IEEEeqnarray}
Similarly, the RF precoders of the FD-HAPS towards the CEUs and its RF combiners towards the BSs are obtained as
\begin{IEEEeqnarray}{rCl}
[\mathbf{g}^{\text{RF}}_{b_c}]_i &=& \frac{1}{\sqrt{M_{\text{h}}}}e^{j\phase [\mathbf{h}_{\text{h},b_{c,2}}]_i},\quad \forall i, b, c,\IEEEyesnumber\IEEEyessubnumber*\label{eq:RF_precoder_far_users}\\
\mathbf{w}_{\text{RF},b} &=& \frac{1}{\sqrt{M_{\text{h}}}}\mathbf{a}_{\text{h}}(\theta^{\text{r},0}_{b,\text{h}}, \varphi^{\text{r},0}_{b,\text{h}}),\quad \forall b, \label{eq:RF_combiner_HAPS}
\end{IEEEeqnarray}
which satisfy \eqref{eq:P1_BS_const_mod_constr}--\eqref{eq:P1_HIBS_combiner_const_mod_constr}.

With the RF precoders $\mathcal{F}^{\text{RF}}$ and $\mathbf{G}^{\text{RF}}$ and the RF combiner $\mathbf{W}_{\text{RF}}$ acquired as above, we define the effective channels on sub-band $c$ between BS $m$ and user $b_{c,k}$, between the FD-HAPS and user $b_{c,k}$, between BS $m$ and the FD-HAPS, and of the SI, respectively, as
\begin{IEEEeqnarray}{rCl}
\tilde{\mathbf{h}}_{m, b_{c,k}} &=& \mathbf{h}^H_{m, b_{c,k}}\mathbf{F}^{\text{RF}}_{m,c}\in\mathbb{C}^{1\times 2},\quad \forall m,b,c,k,\IEEEyesnumber\IEEEyessubnumber*\label{eq:effe_channels}\\
\tilde{\mathbf{h}}_{\text{h}, b_{c,k}} &=& \mathbf{h}^H_{\text{h}, b_{c,k}}\mathbf{G}^{\text{RF}}_{c}\in\mathbb{C}^{1\times N},\quad \forall b,c,k,\\
\tilde{\mathbf{H}}_{m,\text{h},c} &=& \mathbf{W}_{\text{RF}}^H\big(\mathbf{H}^{c}_{m,\text{h}}\big)^H\mathbf{F}^{\text{RF}}_{m,c}\in\mathbb{C}^{N\times 2},\quad \forall m,c,\\
\tilde{\mathbf{H}}_{\text{SI},c} &=& \mathbf{W}_{\text{RF}}^H\mathbf{H}^{c}_{\text{SI}}\mathbf{G}^{\text{RF}}_{c}\in\mathbb{C}^{N\times N},\quad \forall c.
\end{IEEEeqnarray}
Substituting \eqref{eq:effe_channels} and $\mathbf{w}_{b_c}=\mathbf{W}_{\text{RF}}\mathbf{w}_{\text{BB},b_c}$ into \eqref{eq:SINR_HAPS}--\eqref{eq:SINR_near}, the SINRs depend only on the baseband precoders and combiners. For example, the numerators of \eqref{eq:SINR_HAPS}, \eqref{eq:gamma_edge}, \eqref{eq:SINR_near_SIC}, and \eqref{eq:SINR_near} become $\abs{\mathbf{w}^H_{\text{BB},b_c}\tilde{\mathbf{H}}_{b,\text{h},c}\mathbf{f}^{\text{BB}}_{b_{c,2}}}^2$, $\abs{\tilde{\mathbf{h}}_{\text{h},b_{c,2}}\mathbf{g}^{\text{BB}}_{b_c}}^2$, $\abs{\tilde{\mathbf{h}}_{b,b_{c,1}}\mathbf{f}^{\text{BB}}_{b_{c,2}}}^2$, and $\abs{\tilde{\mathbf{h}}_{b,b_{c,1}}\mathbf{f}^{\text{BB}}_{b_{c,1}}}^2$, respectively, and the interference terms $I^{\text{h}}_{b_c}$, $I_{b_{c,2}}$, and $I_{b_{c,1}}$ are expressed similarly. Hence, \eqref{eq:Orig_P1} can be reduced to the following problem:
\begin{equation}\label{eq:P2}
\underset{\substack{\mathcal{F}^{\text{BB}}, \mathcal{G}^{\text{BB}},\\ \mathbf{W}_{\text{BB}}, \vartheta}}{\text{maximize}}\; \frac{B\, U_{\mu}(\vartheta)}{P_{\text{tot}}}\;\; \text{s.t.}\; \eqref{eq:P1_far_user_rate_constr}\text{--}\eqref{eq:P1_qos_near}, \eqref{eq:P1_BS_mat_product_constr}, \eqref{eq:P1_HIBS_mat_product_constr}.
\end{equation}

Problem \eqref{eq:P2} is a non-convex fractional program whose denominator $P_{\text{tot}}$ is a strictly positive convex quadratic function of the baseband precoders. Therefore, we employ Dinkelbach's method \cite{Dinkelbach1967, Zappone2015FnT}, which solves a sequence of parametric problems. For a given $\lambda^{(u)}\geq 0$, the parametric problem at the $u$th Dinkelbach iteration is expressed as
\begin{equation}\label{eq:P_EE_dinkelbach}
\underset{\substack{\mathcal{F}^{\text{BB}}, \mathcal{G}^{\text{BB}},\\ \mathbf{W}_{\text{BB}}, \vartheta}}{\text{maximize}}\; B\,U_{\mu}(\vartheta) - \lambda^{(u)}P_{\text{tot}}\;\; \text{s.t.}\; \eqref{eq:P1_far_user_rate_constr}\text{--}\eqref{eq:P1_qos_near}, \eqref{eq:P1_BS_mat_product_constr}, \eqref{eq:P1_HIBS_mat_product_constr},
\end{equation}
and $\lambda$ is updated as $\lambda^{(u+1)} = B\,U_{\mu}(\vartheta^{\star})/P_{\text{tot}}^{\star}$, where $\star$ denotes the solution of \eqref{eq:P_EE_dinkelbach}. If \eqref{eq:P_EE_dinkelbach} were solved optimally, $\lambda^{(u)}$ would converge to the optimal EE of \eqref{eq:P2} \cite{Dinkelbach1967}. However, \eqref{eq:P_EE_dinkelbach} is still non-convex because of the rate expressions in $U_{\mu}$ and in \eqref{eq:P1_far_user_rate_constr}--\eqref{eq:P1_qos_near}. In the following, we employ some equivalent transformations on \eqref{eq:P_EE_dinkelbach} to identify some hidden convexities, followed by some approximations of the non-convex constraints, and develop a low-complexity iterative algorithm based on the AO and SCA methods \cite{Bezdek2003npsc, beck2010jgo}.

\subsection{Equivalent Transformations}
We introduce the slack variables $\tau_{b_{c,1}}$ and $\tau_{b_{c,2}}$, $\forall b,c$, as lower bounds on the SINRs inside the logarithms in \eqref{eq:rate_near_UEs} and \eqref{eq:rate_edge_UEs}, and define the objective
\begin{equation}\label{eq:Phi}
\Phi^{(u)} \triangleq B\Big(\sum_{b=1}^{N}\sum_{c=1}^{C}\log_2(1+\tau_{b_{c,1}}) + NC\mu\vartheta\Big) - \lambda^{(u)}P_{\text{tot}}.
\end{equation}
Then, \eqref{eq:P_EE_dinkelbach} can be equivalently written as
\begin{IEEEeqnarray*}{lcl}\label{eq:P3}
&\underset{\substack{\mathcal{F}^{\text{BB}}, \mathcal{G}^{\text{BB}},\\ \mathbf{W}_{\text{BB}}, \bm{\tau}, \vartheta}}{\text{maximize}}\,\, & \Phi^{(u)} \IEEEyesnumber \IEEEyessubnumber* \label{eq:P3_Obj}\\
&\text{s.t.} & \gamma_{b_{c,1}} \geq \tau_{b_{c,1}}, \, \forall b,c,\label{eq:P3_const0}\\
&& \gamma_{b_{c,1\rightarrow 2}} \geq \tau_{b_{c,2}}, \, \forall b,c,\label{eq:P3_const1}\\
&& \gamma^{\text{h}}_{b_c} \geq \tau_{b_{c,2}}, \, \forall b,c,\label{eq:P3_const2}\\
&& \gamma_{b_{c,2}} \geq \tau_{b_{c,2}}, \, \forall b,c,\label{eq:P3_const3}\\
&& \log_2(1+\tau_{b_{c,2}}) \geq \vartheta, \, \forall b,c, \label{eq:P3_theta}\\
&& \tau_{b_{c,1}} \geq \Gamma^{\text{CCU}}, \, \forall b,c, \label{eq:P3_const4}\\
&& \eqref{eq:P1_qos_edge}, \eqref{eq:P1_BS_mat_product_constr}, \eqref{eq:P1_HIBS_mat_product_constr},
\end{IEEEeqnarray*}
where $\Gamma^{\text{CCU}} = 2^{r^{\text{CCU}}_{\text{QoS}}}-1$ and $\bm{\tau}$ collects all the variables $\tau_{b_{c,1}}$ and $\tau_{b_{c,2}}$. Constraints \eqref{eq:P3_const1}--\eqref{eq:P3_theta} are equivalent to \eqref{eq:P1_far_user_rate_constr}, and \eqref{eq:P3_const0} and \eqref{eq:P3_const4} are equivalent to \eqref{eq:P1_qos_near}. Moreover, since $\Phi^{(u)}$ increases with $\tau_{b_{c,1}}$, constraint \eqref{eq:P3_const0} is active at the optimum, so that $\log_2(1+\tau_{b_{c,1}})=R_{b_{c,1}}$ in \eqref{eq:Phi}. The objective \eqref{eq:P3_Obj} is concave, since $\log_2(1+\tau)$ is concave and $P_{\text{tot}}$ is convex, and \eqref{eq:P3_theta} is a convex constraint; both admit exponential-cone representations that are supported by standard convex solvers.

Constraints \eqref{eq:P3_const0}--\eqref{eq:P3_const3} are still non-convex. To handle them, we introduce the slack variables $\beta_{b_{c,1}}$, $\beta_{b_{c,1\rightarrow 2}}$, $\beta^{\text{h}}_{b_c}$, and $\beta_{b_{c,2}}$, which upper-bound the interference-plus-noise powers in \eqref{eq:SINR_near}, \eqref{eq:SINR_near_SIC}, \eqref{eq:SINR_HAPS}, and \eqref{eq:SINR_edge}, respectively. Then, constraints \eqref{eq:P3_const0} and \eqref{eq:P3_const1} can be decomposed equivalently into the following pairs of inequalities:
\begin{IEEEeqnarray*}{c}
\frac{\abs{\tilde{\mathbf{h}}_{b,b_{c,1}}\mathbf{f}_{b_{c,1}}^{\text{BB}}}^2}{\beta_{b_{c,1}}} \geq \tau_{b_{c,1}}, \quad I_{b_{c,1}} \leq \beta_{b_{c,1}}, \IEEEyesnumber \IEEEyessubnumber* \label{eq:P3_const0_a} \\
\frac{\abs{\tilde{\mathbf{h}}_{b,b_{c,1}}\mathbf{f}_{b_{c,2}}^{\text{BB}}}^2}{\beta_{b_{c,1\rightarrow 2}}} \geq \tau_{b_{c,2}}, \label{eq:P3_const1_a} \\
\abs{\tilde{\mathbf{h}}_{b,b_{c,1}}\mathbf{f}_{b_{c,1}}^{\text{BB}}}^2 + I_{b_{c,1}} \leq \beta_{b_{c,1\rightarrow 2}}, \label{eq:P3_const1_b}
\end{IEEEeqnarray*}
for all $b$ and $c$. Similarly, constraints \eqref{eq:P3_const2} and \eqref{eq:P3_const3} can be decomposed equivalently into
\begin{IEEEeqnarray*}{c}
\frac{\abs{\mathbf{w}^H_{\text{BB},b_c}\tilde{\mathbf{H}}_{b,\text{h},c}\mathbf{f}^{\text{BB}}_{b_{c,2}}}^2}{\beta^{\text{h}}_{b_c}} \geq \tau_{b_{c,2}},\IEEEyesnumber \IEEEyessubnumber*\label{eq:P3_const2_a}\\
I^{\text{h}}_{b_c} + \sigma_{\text{h}}^2\norm{\mathbf{W}_{\text{RF}}\mathbf{w}_{\text{BB},b_c}}_2^2 \leq \beta^{\text{h}}_{b_c}, \label{eq:P3_const2_b}
\end{IEEEeqnarray*}
and
\begin{IEEEeqnarray*}{c}
\frac{\abs{\tilde{\mathbf{h}}_{\text{h},b_{c,2}}\mathbf{g}^{\text{BB}}_{b_c}}^2}{\beta_{b_{c,2}}} \geq \tau_{b_{c,2}},\IEEEyesnumber \IEEEyessubnumber*\label{eq:P3_const3_a}\\
I_{b_{c,2}} \leq \beta_{b_{c,2}}, \label{eq:P3_const3_b}
\end{IEEEeqnarray*}
respectively, for all $b$ and $c$. The interference constraints in \eqref{eq:P3_const0_a}, \eqref{eq:P3_const1_b}, and \eqref{eq:P3_const3_b} are convex quadratic constraints, i.e., second-order cone (SOC) constraints, and so is \eqref{eq:P3_const2_b} for either fixed baseband precoders or fixed $\mathbf{W}_{\text{BB}}$. Using these decompositions, problem \eqref{eq:P3} can be reformulated as
\begin{IEEEeqnarray*}{lcl}\label{eq:P6}
&\underset{\substack{\mathcal{F}^{\text{BB}}, \mathcal{G}^{\text{BB}}, \mathbf{W}_{\text{BB}},\\ \bm{\tau},\vartheta,\bm{\beta}}}{\text{maximize}}\,\, & \Phi^{(u)} \IEEEyesnumber \IEEEyessubnumber* \label{eq:P6_Obj}\\
&\text{s.t.} & \eqref{eq:P3_const0_a}\text{--}\eqref{eq:P3_const3_b}, \eqref{eq:P3_theta}, \eqref{eq:P3_const4}, \eqref{eq:P1_qos_edge},\nonumber\\
&& \eqref{eq:P1_BS_mat_product_constr}, \eqref{eq:P1_HIBS_mat_product_constr},
\end{IEEEeqnarray*}
where $\bm{\beta}$ collects all the slack variables $\beta$.

Problem \eqref{eq:P6} is still non-convex due to the fractional constraints in \eqref{eq:P3_const0_a}, \eqref{eq:P3_const1_a}, \eqref{eq:P3_const2_a}, and \eqref{eq:P3_const3_a}, and due to the coupling between $\mathbf{W}_{\text{BB}}$ and the baseband precoders in \eqref{eq:P3_const2_a} and \eqref{eq:P3_const2_b}. To this end, we resort to the AO procedure \cite{Bezdek2003npsc}, which decomposes \eqref{eq:P6} into two subproblems involving the blocks of variables $\{\mathcal{F}^{\text{BB}}, \mathcal{G}^{\text{BB}}\}$ and $\mathbf{W}_{\text{BB}}$, respectively, and solves them iteratively.

\subsection{Problem Approximations}
For fixed $\mathbf{W}_{\text{BB}}$, the problem \eqref{eq:P6} is reduced to finding the transmit baseband precoders $\mathcal{F}^{\text{BB}}$ and $\mathcal{G}^{\text{BB}}$, which is still challenging due to the non-convex fractional constraints. In particular, their non-convexity is due to the convex function of form $f(x,y) \triangleq \abs{x}^2/y$, $x\in \mathbb{C}$, $y>0$, on the greater side of the inequality. The first-order Taylor approximation of $f(x,y)$ around a point $(x^{(\ell)}, y^{(\ell)})$ at the $\ell$th SCA iteration is
\begin{equation}\label{eq:taylor}
F^{(\ell)}(x,y; x^{(\ell)}, y^{(\ell)}) = \frac{2\mathfrak{R}\{(x^{(\ell)})^{*}x\}}{y^{(\ell)}} - \frac{\abs{x^{(\ell)}}^2}{(y^{(\ell)})^2}\,y.
\end{equation}
Since $f(x,y)$ is jointly convex, $F^{(\ell)}$ is a global lower bound of $f$, with equality at $(x^{(\ell)}, y^{(\ell)})$. Hence, replacing $f$ by $F^{(\ell)}$ in the fractional constraints yields convex constraints whose feasible set is contained in that of \eqref{eq:P6}.

For brevity, we write $F^{(\ell)}(x,y)$ for $F^{(\ell)}(x,y; x^{(\ell)}, y^{(\ell)})$ and define $x_{b_{c,1}}\triangleq\tilde{\mathbf{h}}_{b,b_{c,1}}\mathbf{f}_{b_{c,1}}^{\text{BB}}$, $x_{b_{c,1\rightarrow 2}}\triangleq\tilde{\mathbf{h}}_{b,b_{c,1}}\mathbf{f}_{b_{c,2}}^{\text{BB}}$, $x^{\text{h}}_{b_c}\triangleq\mathbf{w}^H_{\text{BB},b_c}\tilde{\mathbf{H}}_{b,\text{h},c}\mathbf{f}^{\text{BB}}_{b_{c,2}}$, and $x_{b_{c,2}}\triangleq\tilde{\mathbf{h}}_{\text{h},b_{c,2}}\mathbf{g}^{\text{BB}}_{b_c}$. Therefore, for fixed $\mathbf{W}_{\text{BB}}$, the convex subproblem that is solved at the $\ell$th SCA iteration \cite{beck2010jgo} to find the transmit baseband precoders is given as
\begin{IEEEeqnarray*}{lcl}\label{eq:P6_sub1}
&\underset{\Xi}{\text{maximize}}\,\, & \Phi^{(u)} \IEEEyesnumber \IEEEyessubnumber* \label{eq:P6_sub1_Obj}\\
&\text{s.t.} & F^{(\ell)}\big(x_{b_{c,1}}, \beta_{b_{c,1}}\big) \geq \tau_{b_{c,1}}, \, \forall b,c,\label{eq:P6_sub1_F0}\\
&& F^{(\ell)}\big(x_{b_{c,1\rightarrow 2}}, \beta_{b_{c,1\rightarrow 2}}\big) \geq \tau_{b_{c,2}}, \, \forall b,c,\label{eq:P6_sub1_F1}\\
&& F^{(\ell)}\big(x^{\text{h}}_{b_c}, \beta^{\text{h}}_{b_c}\big) \geq \tau_{b_{c,2}}, \, \forall b,c,\label{eq:P6_sub1_F2}\\
&& F^{(\ell)}\big(x_{b_{c,2}}, \beta_{b_{c,2}}\big) \geq \tau_{b_{c,2}}, \, \forall b,c,\label{eq:P6_sub1_F3}\\
&& I_{b_{c,1}} \leq \beta_{b_{c,1}}, \eqref{eq:P3_const1_b}, \eqref{eq:P3_const2_b}, \eqref{eq:P3_const3_b}, \eqref{eq:P3_theta}, \eqref{eq:P3_const4},\nonumber\\*
&& \eqref{eq:P1_qos_edge}, \eqref{eq:P1_BS_mat_product_constr}, \eqref{eq:P1_HIBS_mat_product_constr},
\end{IEEEeqnarray*}
where $\Xi = \{\mathcal{F}^{\text{BB}}, \mathcal{G}^{\text{BB}}, \bm{\tau}, \vartheta, \bm{\beta}\}$ collects the optimization variables of subproblem \eqref{eq:P6_sub1}.

Next, the baseband combiners at the FD-HAPS for fixed transmit baseband precoders are obtained by solving the following subproblem at the $\ell$th SCA iteration:
\begin{IEEEeqnarray*}{lcl}\label{eq:P6_sub2}
&\underset{\Upsilon}{\text{maximize}}\,\, & \Phi^{(u)} \IEEEyesnumber \IEEEyessubnumber* \label{eq:P6_sub2_Obj}\\
&\text{s.t.} & F^{(\ell)}\big(x^{\text{h}}_{b_c}, \beta^{\text{h}}_{b_c}\big) \geq \tau_{b_{c,2}}, \, \forall b,c,\label{eq:P6_sub2_G}\\
&&\eqref{eq:P3_const0}, \eqref{eq:P3_const1}, \eqref{eq:P3_const3}, \eqref{eq:P3_theta},\nonumber\\
&& \eqref{eq:P3_const4}, \eqref{eq:P3_const2_b}, \eqref{eq:P1_qos_edge},
\end{IEEEeqnarray*}
where the set $\Upsilon = \{\mathbf{W}_{\text{BB}}, \bm{\tau}, \vartheta, \bm{\beta}^{\text{h}}\}$ collects the optimization variables, $\bm{\beta}^{\text{h}}$ collects all $\beta^{\text{h}}_{b_c}$, and the Taylor approximation in \eqref{eq:P6_sub2_G} is taken with respect to $\mathbf{w}_{\text{BB},b_c}$. For fixed baseband precoders, $P_{\text{tot}}$ is a constant, and the SINRs in \eqref{eq:P3_const0}, \eqref{eq:P3_const1}, and \eqref{eq:P3_const3} are constants; hence, these constraints are linear in $\bm{\tau}$.

Both subproblems \eqref{eq:P6_sub1} and \eqref{eq:P6_sub2} are convex and can be solved efficiently by interior-point methods. The SCA procedure must be initialized with a feasible point of \eqref{eq:P6}, which can be found by first solving a feasibility version of \eqref{eq:P6_sub1} that maximizes the smallest SINR margin with respect to the QoS thresholds. By combining the Dinkelbach update with the two subproblems, we outline the proposed algorithm in Algorithm~\ref{algo:Algo1}.

\textit{Remark 1 (Parallel implementation):} Since $P_{\text{tot}}$ is separable across the sub-bands, the sub-bands in \eqref{eq:P6_sub1} are coupled only through \eqref{eq:P1_BS_mat_product_constr}, \eqref{eq:P1_HIBS_mat_product_constr}, and $\vartheta$. Replacing $\vartheta$ in \eqref{eq:P3_theta} by a local copy $\vartheta_c\geq\vartheta$ for sub-band $c$ and dualizing \eqref{eq:P1_BS_mat_product_constr}, \eqref{eq:P1_HIBS_mat_product_constr}, and $\vartheta_c\geq\vartheta$ with the multipliers $\nu_b$, $\nu_{\text{h}}$, and $\xi_c\geq 0$, the partial Lagrangian of \eqref{eq:P6_sub1} splits into $C$ single-sub-band problems, in which the powers of BS $b$ and the FD-HAPS are priced by $\lambda^{(u)}/\varrho_{\text{b}}+\nu_b$ and $\lambda^{(u)}/\varrho_{\text{h}}+\nu_{\text{h}}$ and $NC\mu B\vartheta$ is replaced by $\xi_c\vartheta_c$, plus the scalar problem $\max_{\vartheta\geq r^{\text{CEU}}_{\text{QoS}}}(NC\mu B-\sum_{c}\xi_c)\vartheta$. These problems are solved in parallel, and the multipliers are updated by the projected subgradient method \cite{Palomar2006JSAC}. Since \eqref{eq:P6_sub1} is convex, strong duality holds under Slater's condition, so the dual approach attains the solution of \eqref{eq:P6_sub1}; \eqref{eq:P6_sub2} decouples similarly.

\begin{algorithm}[t]
\KwInput{$r^{\text{CEU}}_{\text{QoS}}$, $r^{\text{CCU}}_{\text{QoS}}$, $\mu$, $\tilde{\mathbf{h}}_{m,b_{c,k}}, \tilde{\mathbf{h}}_{\text{h},b_{c,k}}, \tilde{\mathbf{H}}_{m,\text{h},c}, \tilde{\mathbf{H}}_{\text{SI},c}, \forall m,b,c,k$, $P_{\text{max},\text{h}}$, $P_{\text{max},b},\forall b$, $I_{\text{max}}$, $\epsilon$}
\KwOutput{$\{\mathbf{F}^{\text{BB}}_{b,c}\}_{b,c}$, $\{\mathbf{G}^{\text{BB}}_c\}_{c=1}^{C}$, $\mathbf{W}_{\text{BB}}$}
\KwData{$u:=0$, a feasible point $\{\mathcal{F}^{\text{BB},(0)}, \mathcal{G}^{\text{BB},(0)}, \mathbf{W}^{(0)}_{\text{BB}}\}$, and $\lambda^{(0)}$ equal to its EE}
\Repeat{$\Phi^{(u)}\leq\epsilon$ \text{or} $u > I_{\text{max}}$}
{set $\ell:=0$\;
\Repeat{$\Phi^{(u)}$ \text{convergence or} $\ell > I_{\text{max}}$}
{solve \eqref{eq:P6_sub1} by SCA for $\mathcal{F}^{\text{BB}}$ and $\mathcal{G}^{\text{BB}}$, with $\mathbf{W}_{\text{BB}}$ fixed\;
solve \eqref{eq:P6_sub2} by SCA for $\mathbf{W}_{\text{BB}}$, with $\mathcal{F}^{\text{BB}}$ and $\mathcal{G}^{\text{BB}}$ fixed\;
update $\ell:=\ell+1$\;}
update $\lambda^{(u+1)} = B\,U_{\mu}(\vartheta^{\star})/P_{\text{tot}}^{\star}$ and $u:=u+1$\;
}
\caption{Dinkelbach-based AO algorithm for EE maximization.}\label{algo:Algo1}
\end{algorithm}

\subsection{Convergence and Complexity Analysis}
The approximations $F^{(\ell)}$ in \eqref{eq:taylor} satisfy the following properties: (i) $f(x,y) \geq F^{(\ell)}(x,y; x^{(\ell)}, y^{(\ell)})$ for all $x\in\mathbb{C}$ and $y>0$; (ii) $f(x^{(\ell)},y^{(\ell)}) = F^{(\ell)}(x^{(\ell)},y^{(\ell)}; x^{(\ell)}, y^{(\ell)})$; and (iii) $\nabla f(x^{(\ell)},y^{(\ell)}) = \nabla F^{(\ell)}(x^{(\ell)},y^{(\ell)}; x^{(\ell)}, y^{(\ell)})$. By (i), every feasible point of \eqref{eq:P6_sub1} is feasible for \eqref{eq:P6} with fixed $\mathbf{W}_{\text{BB}}$, and by (ii), the solution of the $\ell$th SCA iteration is feasible at the $(\ell+1)$th iteration. Hence, $\Phi^{(u)}$ does not decrease over the SCA iterations, and since it is bounded from above by the power constraints, it converges; by (iii) and \cite[Proposition 3.2]{beck2010jgo}, the limit point satisfies the Karush--Kuhn--Tucker (KKT) conditions of \eqref{eq:P6} with fixed $\mathbf{W}_{\text{BB}}$. The same holds for \eqref{eq:P6_sub2}, and since each AO block update starts from the previous, still feasible, solution, the AO procedure yields a non-decreasing and bounded, hence convergent, sequence of $\Phi^{(u)}$.

For the Dinkelbach iterations, let $\mathbf{x}^{(u)}$ be the solution of the $u$th iteration, whose EE is $\lambda^{(u+1)}$; then, $\Phi^{(u+1)}(\mathbf{x}^{(u)})=0$. Since the AO procedure at the $(u+1)$th iteration starts from $\mathbf{x}^{(u)}$ and does not decrease $\Phi^{(u+1)}$, its solution satisfies $B\,U_{\mu} - \lambda^{(u+1)}P_{\text{tot}} \geq 0$, i.e., $\lambda^{(u+2)}\geq\lambda^{(u+1)}$. The sequence $\{\lambda^{(u)}\}$ is therefore non-decreasing and bounded from above, because the rates are bounded and $P_{\text{tot}}\geq P_{\text{c}}>0$; hence, Algorithm~\ref{algo:Algo1} converges, although the obtained solution is not necessarily globally optimal for \eqref{eq:P2}.

Finally, subproblem \eqref{eq:P6_sub1} has $n_1 = C(2N^2 + 14N) + 1$ real variables ($8NC$ for $\mathcal{F}^{\text{BB}}$, $2N^2C$ for $\mathcal{G}^{\text{BB}}$, $6NC$ for $\bm{\tau}$ and $\bm{\beta}$, and one for $\vartheta$), $4NC$ SOC constraints of dimension $\mathcal{O}(N)$, $N+1$ power constraints, and $\mathcal{O}(NC)$ three-dimensional exponential cones. An interior-point method needs $\mathcal{O}(\sqrt{NC})$ iterations, each costing $\mathcal{O}(n_1^2 CN^2)$ \cite{BenTal2001}; hence, its worst-case cost is $\mathcal{O}(C^{3.5}N^{6.5})$ when solved jointly, and $\mathcal{O}(N^{6.5})$ per sub-band and dual iteration with Remark~1. Subproblem \eqref{eq:P6_sub2}, with $C(2N^2 + 3N) + 1$ real variables and $NC$ SOC constraints, has the same order. The total cost is this per-iteration cost multiplied by the numbers of Dinkelbach, AO, and SCA iterations.

\begin{table}[h!]
\renewcommand{\arraystretch}{0.95}
\caption{Simulation Parameters}
\label{tab:system_parameter}
\centering
\begin{tabular}{p{0.35\columnwidth}||p{0.53\columnwidth}}
\hline
\bfseries Parameters & \bfseries Value\\
\hline
\hline
No. of BSs, clusters per cell & $N=3$, $C=3$; the FD-HAPS serves $Q=10$ such configurations\\
\hline
Terrestrial cell radius (m) & $R\in\{100, 250, 500, 1000, 1500, 2000\}$\\
\hline
Urban area radius, HAPS altitude & 30 km, 22 km \cite{kurt2021IEEEsnt}\\
\hline
Carrier frequency, sub-band bandwidth & $f=28$ GHz \cite{ITU_Report_HAPS_mmWave_2000}, $B=5$ MHz\\
\hline
No. of antennas: BS, HAPS (per UPA) & $M_{\text{b}_x}=M_{\text{b}_z}=8$; $M_{\text{h}_x}=M_{\text{h}_y}=10$\\
\hline
Max. element gain, side-lobe level \cite{3GPP_TR38901} & $A_{\text{max}}=G_{\text{max}}=8$ dBi, $A_{\text{m}}=G_{\text{m}}=30$ dB\\
\hline
3 dB beamwidths (BS, HAPS) \cite{3GPP_TR38901} & $\varphi_{\text{3dB}}=\varphi^x_{\text{3dB}}=65^\circ$, $\theta_{\text{3dB}}=\varphi^y_{\text{3dB}}=65^\circ$\\
\hline
Maximum transmit power & $P_{\text{max},b}=45$ dBm; $P_{\text{max},\text{h}}=50$ dBm, i.e., $P_{\text{max},\text{h}}/Q=40$ dBm per configuration\\
\hline
Residual SI factor & $\kappa=-35$ dB for both FD relays (same active cancellation)\\
\hline
Noise power & $\sigma^2=-174$ dBm/Hz $+\,10\log_{10}B$\\
\hline
QoS (EE design) & $r^{\text{CCU}}_{\text{QoS}}=r^{\text{CEU}}_{\text{QoS}}=0.1$ bits/s/Hz\\
\hline
Power model & $\varrho_{\text{b}}=\varrho_{\text{h}}=0.35$; $P_{\text{b},0}=10$ W, $P_{\text{h},0}=20$ W (HAPS circuit power shared by the $Q$ configurations); $P_{\text{RF}}=40$ mW, $P_{\text{PS}}=30$ mW\\
\hline
BS--user path loss (dB), $d$ in m \cite{3GPP_TR38901} & NLoS: $32.4+20\log_{10}f^{\text{GHz}}+31.9\log_{10}d$, shadowing $\sigma_{\text{SF}}=8.2$ dB, $L=5$ paths\\
\hline
HAPS links (dense urban) & Rician $K_{\text{R}}=10$ dB, free-space path loss, $\sigma_{\text{SF}}=0.6$--$2.9$ dB \cite{3GPP_TR38811}\\
\hline
\end{tabular}
\end{table}

\interdisplaylinepenalty=2500
\section{Simulation Results and Discussion}
This section evaluates the performance of the proposed design, obtained with Algorithm~\ref{algo:Algo1}, against the benchmark schemes under various system settings.

\begin{figure}[t]
\centering
\includegraphics[width=\columnwidth]{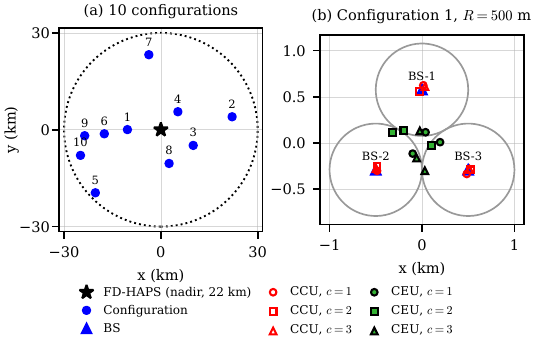}
\caption{Top view of an example topology: (a) the $Q=10$ three-cell configurations served by the FD-HAPS and (b) configuration 1 with $N=3$, $C=3$, and $R=500$ m.}
\label{fig:topology_example}
\end{figure}

\begin{figure}[t]
\centering
\includegraphics[width=\columnwidth]{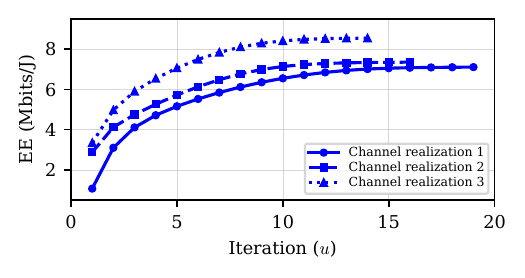}
\caption{EE of Algorithm~\ref{algo:Algo1} versus iteration $u$ (Scheme-1, $R=500$ m) for three channel realizations.}
\label{fig:convergence}
\end{figure}

\begin{figure*}[t]
\centering
\includegraphics[width=\textwidth]{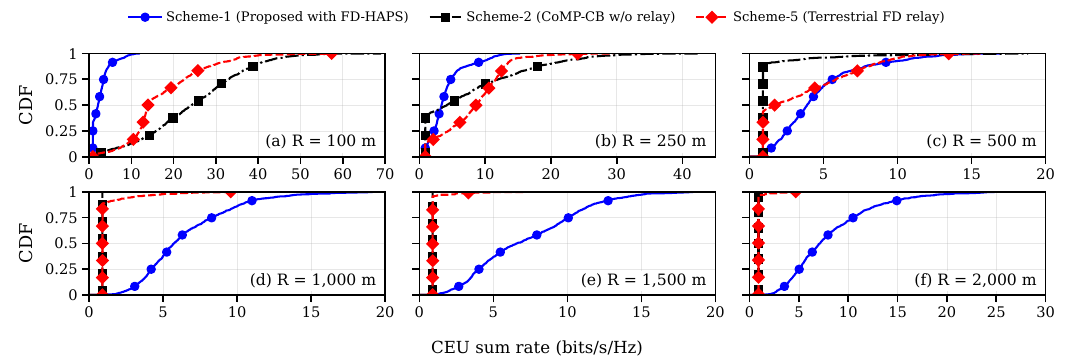}
\caption{CDFs of the CEU sum rate of Schemes 1, 2, and 5 for $R\in\{100, 250, 500, 1000, 1500, 2000\}$ m.}
\label{fig:cdf_rate}
\end{figure*}

\begin{figure*}[t]
\centering
\includegraphics[width=\textwidth]{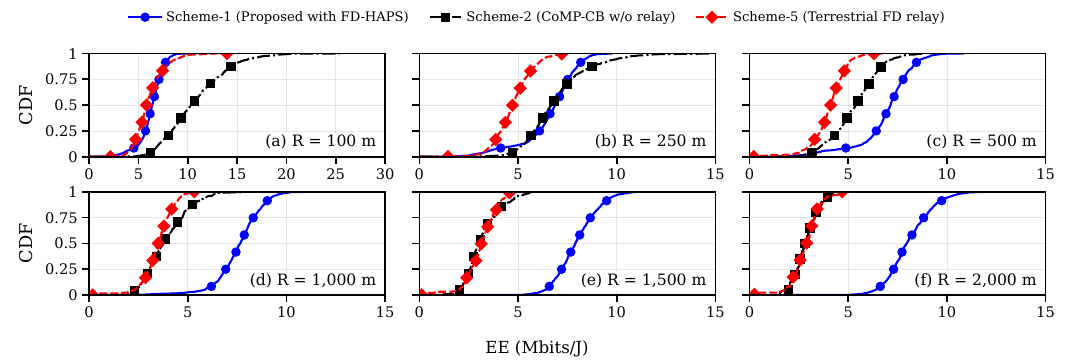}
\caption{CDFs of the EE of Schemes 1, 2, and 5 for $R\in\{100, 250, 500, 1000, 1500, 2000\}$ m.}
\label{fig:cdf_ee}
\end{figure*}

The FD-HAPS is located at $(0, 0, 22)$ km, above the center of a dense urban area of radius 30 km, and serves $Q=10$ configurations of $N=3$ adjacent terrestrial cells of radius $R$, each cell with a BS at its center and $C=3$ clusters of one CCU and one CEU; the HAPS power budget is shared equally among the $Q$ configurations. The configurations are placed at random in the area, with the CCUs close to their BSs and the CEUs near the common edge of the three cells, as illustrated in Fig.~\ref{fig:topology_example}. For each cell radius, the results are obtained from $50$ random topologies with $20$ independent channel realizations each, i.e., $1000$ channel realizations, and all schemes are evaluated on the same channel realizations. A channel realization is in outage at a target rate $r_{\text{QoS}}$ when the max--min rate over all $2NC$ users is below $r_{\text{QoS}}$. The system parameters are summarized in Table~\ref{tab:system_parameter}. All convex subproblems are solved with CVX~\cite{cvx}.
To assess whether an FD-HAPS is a worthwhile relay for the CEUs, we compare the proposed Scheme-1, ``Joint design with FD-HAPS (with NOMA)'', with four benchmarks. All schemes share the same topologies, channels, power budgets, QoS constraints, and max--min rate and EE design criteria, and each benchmark differs from Scheme-1, or, for Scheme-3, from Scheme-2, in a single component, so that the performance gap can be attributed to that component. The four benchmark schemes are described below.
\begin{enumerate}
    \item Scheme-2: ``Joint design without relay (with NOMA)'', i.e., terrestrial CoMP coordinated beamforming \cite{gesbert2010IEEEjsac}, which reveals how much of the gain of Scheme-1 comes from the FD-HAPS rather than from BS coordination alone.
    \item Scheme-3: ``Uncoordinated design without relay (with NOMA)'', where each BS ignores the ICI and the resulting rates are evaluated with the actual ICI; it represents conventional cellular operation and shows how severe the cell-edge ICI is.
    \item Scheme-4: ``Joint design with FD-HAPS (with OMA)'', where the CCU and CEU of each cluster use orthogonal sub-bands of bandwidth $B/2$, which isolates the benefit of NOMA in the presence of large antenna arrays.
    \item Scheme-5: ``Joint design with terrestrial FD relay (with NOMA)'', where the FD-HAPS is replaced by a terrestrial FD decode-and-forward relay at the center of the configuration and at the BS height, with the same transmit power ($P_{\text{max},\text{h}}/Q$) and antenna arrays. Its links are NLoS, its co-located transmit and receive panels offer no passive SI suppression, and its circuit power is not shared. This benchmark reveals whether the gains of Scheme-1 come from relaying in general or from the HAPS itself.
\end{enumerate}
Note that $\kappa$ models only the active SI cancellation; the passive isolation is captured by $\mathbf{H}^{c}_{\text{SI}}$. Hence, with $\kappa=-35$ dB~\cite{duarte2012IEEEtwc}, the effective SI-to-noise gain is about $-56$ dB for the FD-HAPS but $+79$ dB for the terrestrial FD relay.

Fig.~\ref{fig:convergence} shows the EE achieved by Algorithm~\ref{algo:Algo1} after each iteration for three random channel realizations with $R=500$ m. The EE increases monotonically and converges within $20$ iterations, as neither the Dinkelbach update nor the SCA steps, which solve convex inner approximations, can decrease the EE, which is bounded.

\begin{figure*}[t]
\centering
\includegraphics[width=\textwidth]{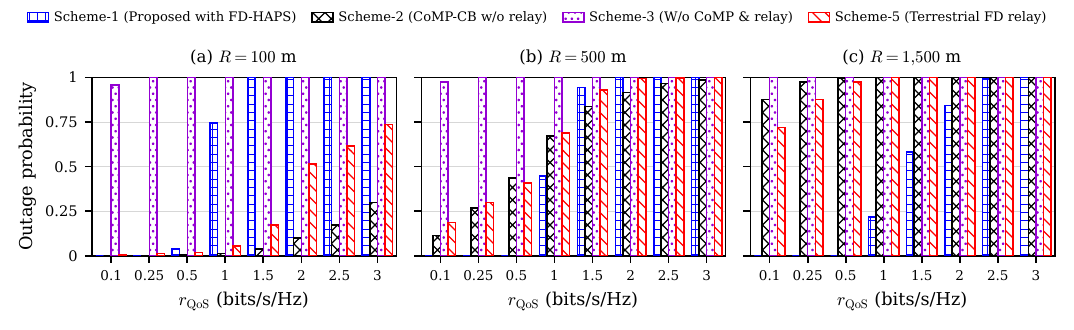}
\caption{Outage probability versus the QoS target $r_{\text{QoS}}$ of all users, Schemes 1, 2, 3, and 5, $R\in\{100,500,1500\}$ m.}
\label{fig:outage}
\end{figure*}

\begin{figure*}[t]
\centering
\includegraphics[width=\textwidth]{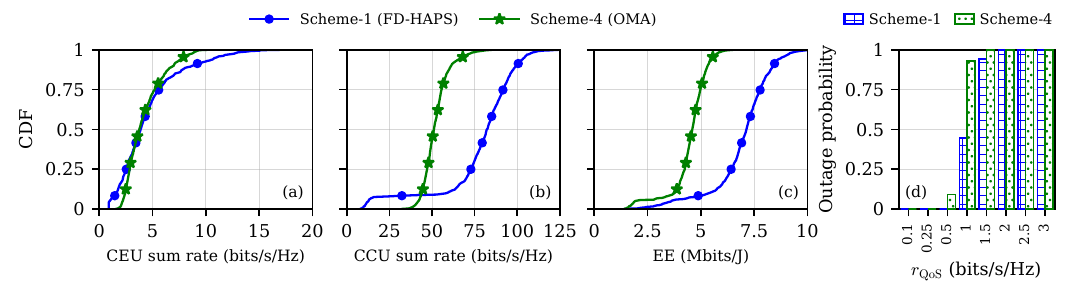}
\caption{CDFs of (a) CEU sum rate, (b) CCU sum rate, and (c) EE, and (d) outage probability of Scheme-1 (NOMA) and Scheme-4 (OMA), $R=500$ m.}
\label{fig:noma_oma}
\end{figure*}

\textit{CEU Sum Rate:} Fig.~\ref{fig:cdf_rate} plots and compares the CDFs of the CEU sum rate of Schemes 1, 2, and 5. In both Figs.~\ref{fig:cdf_rate} and~\ref{fig:cdf_ee}, the CDFs 
are constructed using only those realizations in which 
the respective scheme satisfies the QoS constraints. Scheme-3 satisfies them in only about $2\%$ of the realizations at $R=100$ and $250$~m and in none for larger radii, and is thus omitted. For $R\le 250$~m, Scheme-2 achieves the highest CEU sum rate, e.g., a median of $24.3$ versus $13.9$ and $2.1$~bits/s/Hz for Schemes 5 and 1 at $R=100$~m, because the nearby BSs provide strong direct links to the CEUs but also strongly interfere with the FD-HAPS--CEU links of Scheme-1. As $R$ increases, the NLoS terrestrial links weaken, and for $R\ge 500$~m, the CEUs of Schemes 2 and 5 mostly receive only their minimum rate, i.e., a CEU sum rate of $0.9$~bits/s/Hz, while their fractions of feasible realizations fall to $42\%$ and $54\%$ at $R=1000$~m and to $4\%$ and $13\%$ at $R=2000$~m. In contrast, Scheme-1 is always feasible, and its median CEU sum rate grows from $2.1$ to $7.1$~bits/s/Hz as $R$ increases from $100$ to $2000$~m, since the FD-HAPS links hardly depend on the cell size, whereas larger distances reduce the BS interference at the CEUs and the overlap of the FD-HAPS beams.

\textit{Energy Efficiency:} Fig.~\ref{fig:cdf_ee} shows that the EE follows the same trend. Scheme-2 is the most energy efficient at $R=100$~m (median of $10.3$ versus $6.4$~Mbits/J for Scheme-1), the two schemes are on par at $R=250$~m, and for $R\ge 500$~m, Scheme-1 achieves the highest median EE, $7.1$--$8.0$~Mbits/J, i.e., $1.3$--$2.8$ and $1.7$--$2.8$ times that of Schemes 2 and 5, respectively. This is because Schemes 2 and 5 need little power in small cells but much more power to reach the distant CEUs in large cells. The EE of Scheme-5 stays below that of Scheme-1 at every radius, since its residual SI limits its BS--relay links and its circuit power is not shared.

\textit{Outage Study:} Fig.~\ref{fig:outage} plots the outage probability versus $r_{\text{QoS}}$. For $R=100$ m, Schemes 2 and 5 have the lowest outage probability, e.g., $0.01$ and $0.05$ at $r_{\text{QoS}}=1$ bits/s/Hz versus $0.74$ for Scheme-1, whose max--min rate is limited by the FD-HAPS--CEU links, which suffer from strong BS interference. For $R=500$ m, Scheme-1 has no outage up to $r_{\text{QoS}}=0.5$ bits/s/Hz, where Schemes 2 and 5 already reach $0.44$ and $0.41$, and it remains the best scheme up to $1$ bits/s/Hz. For larger targets, the realizations with strong direct links let Scheme-2 slightly outperform it, as the FD-HAPS--CEU rates are limited by the HAPS power $P_{\text{max},\text{h}}/Q$. For $R=1500$ m, Schemes 2 and 5 are in outage in $88\%$ and $72\%$ of the realizations even at $0.1$ bits/s/Hz, since their terrestrial links cannot reach the distant CEUs, whereas Scheme-1 has no outage up to $0.5$ bits/s/Hz and only $0.22$ at $1$ bits/s/Hz. Scheme-3 is almost always in outage, since its uncoordinated ICI is too strong at the cell edge.

\textit{NOMA versus OMA:} Fig.~\ref{fig:noma_oma} compares Scheme-1 with Scheme-4 at $R=500$ m. Both meet the QoS constraints in all realizations, but NOMA increases the median CCU sum rate from $51.2$ to $82.3$ bits/s/Hz (Fig.~\ref{fig:noma_oma}(b)) and the median EE from $4.6$ to $7.1$ Mbits/J, i.e., by about $55\%$ (Fig.~\ref{fig:noma_oma}(c)), and halves the outage probability at $r_{\text{QoS}}=1$ bits/s/Hz, from $0.93$ to $0.45$ (Fig.~\ref{fig:noma_oma}(d)). With NOMA, each CCU uses the whole sub-band of its cluster instead of half of it, while the CEU stream, removed by SIC, causes it no interference. The median CEU sum rate, in contrast, barely changes, from $3.8$ to $3.9$ bits/s/Hz (Fig.~\ref{fig:noma_oma}(a)), since the FD-HAPS--CEU links are power-limited, and halving the bandwidth also halves the noise power.

\begin{figure}[!tb]
\centering
\includegraphics[width=\columnwidth]{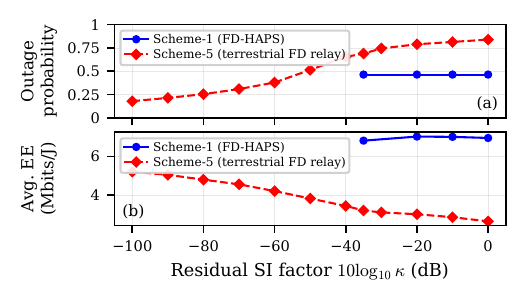}
\caption{Effect of the residual SI factor $\kappa$ on (a) the outage probability at $r_{\text{QoS}}=1$ bits/s/Hz and (b) the mean EE of Schemes 1 and 5, $R=500$ m.}
\label{fig:si}
\end{figure}

\textit{Impact of Residual SI:} Fig.~\ref{fig:si} plots the outage probability and the mean EE of the two FD relays versus the residual SI factor $\kappa$ (in dB), evaluated on the first $200$ channel realizations. As $\kappa$ increases from $-100$ to $0$ dB, the outage probability of Scheme-5 rises from $0.18$ to $0.84$ and its mean EE falls from $5.2$ to $2.6$ Mbits/J, since its residual SI, without passive suppression, increasingly limits the BS--relay link. In contrast, Scheme-1 is virtually insensitive to $\kappa$. Its outage probability stays at about $0.46$ and its mean EE at about $7$ Mbits/J, because the $100$ m Tx--Rx separation keeps its residual SI far below the noise even for $\kappa=0$ dB. Hence, the terrestrial relay attains a lower outage probability than the FD-HAPS only if it cancels its SI below about $-55$ dB, i.e., $20$ dB more than assumed for the FD-HAPS, and even then its EE remains lower, owing to its NLoS links and unshared circuit power.

\vspace{-0.5\baselineskip}
\section{Conclusion}
This work addresses the low data rates experienced by CEUs in dense urban multi-cell networks due to weak desired links and strong ICI. To this end, we proposed an FD-HAPS-assisted relaying architecture that exploits favorable LoS propagation and employs NOMA. We formulated an EE maximization problem to jointly optimize the hybrid precoders and combiners while ensuring fairness among CEUs, and developed a convergent algorithm based on Dinkelbach's method, AO, and SCA. Numerical results showed that the proposed scheme satisfies all users' QoS requirements and achieves the highest EE among the considered schemes for medium and large cells, whereas terrestrial coordination remains preferable for small cells. NOMA approach further improves EE over OMA, while effective passive SI isolation makes the FD-HAPS relatively insensitive to residual SI. These results demonstrate the potential of HAPS to enhance CEU performance and motivate its integration into nGB networks.

\bibliography{ref_haps.bib}
\bibliographystyle{IEEEtran}
\end{document}